\documentclass[aps,prd,twocolumn,superscriptaddress,nofootinbib,longbibliography]{revtex4-2}

\usepackage{graphicx}
\usepackage{amsmath,amssymb}
\usepackage{natbib}
\usepackage[usenames,dvipsnames]{xcolor}
\usepackage{hyperref}
\hypersetup{colorlinks=true, linkcolor=BrickRed, citecolor=NavyBlue,
            urlcolor=NavyBlue}

\providecommand{\Ha}{\ensuremath{{\rm H}\alpha}}
\providecommand{\Hb}{\ensuremath{{\rm H}\beta}}

\providecommand{\NII}{\ensuremath{[\ion{N}{ii}]}}

\providecommand{\ion}[2]{\mbox{#1\,\textsc{\lowercase{#2}}}}

\providecommand{\Msun}{\ensuremath{M_\odot}}

\providecommand{\lsfr}{\ensuremath{\log_{10}\mathrm{SFR}}}

\providecommand{\JWST}{JWST}

\providecommand{\micron}{\ensuremath{\mu\mathrm{m}}}        

\begin{document}


\title{A unified galaxy model
       for UV and H$\alpha$ emission at $z>4$\\
       from \JWST\ to Roman and SPHEREx}

\newcommand\affSL{  
\affiliation{Department of Physics, Ben-Gurion University of the Negev, Be'er Sheva 84105, Israel}
\affiliation{Department of Applied Mathematics and Theoretical Physics, University of Cambridge, Wilberforce Road, Cambridge, CB3 0WA, UK}
}

\newcommand\affBS{
\affiliation{Department of Physics, Ben-Gurion University of the Negev, Be'er Sheva 84105, Israel}
}
\newcommand\affAL{
\affiliation{Department of Physics and Astronomy, University of Pennsylvania, 209 South 33rd Street, Philadelphia, PA 19104, USA}}

\author{Sarah Libanore}
\affSL

\author{Adam Lidz}
\affAL

\author{Ely D. Kovetz}
\affBS


\begin{abstract}
JWST is constraining early phases of the cosmic star-formation history and the properties of the galaxies that drive reionization. Detailed spectroscopic measurements are mostly limited to the brightest objects, so population-level statistics provide important insights into more typical galaxies. We construct a 
15-parameter model connecting dark-matter halos to their star formation, UV and H$\alpha$ emission, and dust attenuation. We perform joint fits to HST and JWST datasets, including UV luminosity functions at $4<z<13$, H$\alpha$ luminosity functions at $4<z<6.6$, and Balmer decrements (H$\alpha$/H$\beta$) of individual galaxies. At fixed halo mass, the median star-formation efficiency declines towards high redshift while the UV scatter grows. The fit prefers a super-linear scaling between H$\alpha$ and star-formation rate (SFR) at $2.3\sigma$, and the population-averaged H$\alpha$-to-UV ratio falls below standard calibrations, possibly reflecting bursty star formation, enhanced ionizing-photon escape, stronger dust attenuation, or non-standard stellar populations.  Our empirically calibrated modeling framework sharpens forecasts for upcoming Roman Space Telescope observations and SPHEREx line-intensity mapping surveys. Roman will tighten star-formation parameters by up to a factor of $\sim 3.5$ relative to our current bounds, while SPHEREx measurements of the H$\alpha$ power spectrum will constrain the normalization and scatter of the H$\alpha$\,-\,SFR relation and the redshift evolution of its dust attenuation, probing galaxies beyond both the bright and faint ends of current samples. Our framework is publicly available, modular, and can be extended to fit new datasets as they arrive. 
\end{abstract}

\maketitle


\section{Introduction}
\label{sec:intro}

Galaxies that formed in the first billion years drove the Epoch of Reionization (EoR) and the early build-up of stellar mass~\cite{Stark2016,Robertson2022}.
Until recently, they have been studied mainly through their rest-frame ultraviolet (UV) emission, measured by the Hubble Space Telescope (HST) up to $z\simeq10$ in blank~\cite{Bouwens2021} and lensed fields~\cite{Bouwens:2022ojz}. The James Webb Space Telescope (\JWST) is pushing these measurements to higher redshifts and fainter luminosities: its surveys, which differ in area, depth and completeness, now measure the UV luminosity function (UVLF) up to $z\simeq14$~\cite{Harikane2023,Donnan2023a,Donnan2023b,PerezGonzalez2023,Leung2023,Bouwens2023a,Adams2024,McLeod2024,Finkelstein2024,Casey2024,Willott2024,Robertson:2023nyv,Chemerynska2024,Donnan2024,Harikane2025,Whitler2025} and down to $M_{\rm UV}\simeq-12 $ with lensing~\cite{Atek2026}. 

These data have challenged pre-\JWST\ expectations more than once. The first photometric samples suggested an overabundance of $z\simeq7$\,-\,$9$  galaxies too massive for the standard astrophysical and cosmological ($\Lambda$CDM) models~\cite{Labbe2023,BoylanKolchin2023}, a tension that spectroscopy and larger samples have since substantially reduced, showing that such massive galaxies are rarer than first reported~\cite{Wang2024,Desprez2024}. The abundance of UV-bright galaxies at $z\gtrsim10$, instead, has persisted: the bright end of the UVLF evolves more slowly than pre-JWST models predicted~\cite{Harikane2023,Finkelstein2024,McLeod2024,Chemerynska2024,Donnan2024,Harikane2025,Whitler2025}. On the other hand, lensed fields find no turnover in the UVLF at the faint end, unlike what is expected by radiative feedback or star-formation thresholds~\cite{Atek2026}.

\JWST\ also measures the rest-frame optical emission lines of these galaxies, which trace their recent star formation, gas, metal enrichment, and dust abundance. Their H$\alpha$-to-UV ratios, an indicator of recent bursts~\cite{Weisz2012,Emami2019}, and their spectra suggest that star formation is bursty at high $z$~\cite{Tacchella2023,Endsley2023,Endsley2024,Looser2024,Boyett2024,Austin:2025hxd}, and more so in low-mass halos~\cite{Munoz:2026gxp}; their line ratios measure the gas-phase metallicity~\cite{Nakajima2023,Curti2024,Sanders2024} and, through the Balmer decrement,~i.e.,~the \Ha-to-\Hb\ ratio, the nebular dust attenuation~\cite{Shapley2023,Sandles2024,Tsujita2025,Sanders_2025}. Line luminosity functions are now available as well, for H$\alpha$ at $z>4$~\cite{CoveloPaz2025,Fu2025,Lin2025} and [O\,\textsc{iii}]+H$\beta$ at $z\simeq7$\,-\,$9$~\cite{Meyer2024,Meyer2026,Matthee:2022rbw}.

These results have reopened questions about the EoR, such as which galaxies dominate the ionizing photon budget~\cite{Atek2024}, whether they produce more ionizing photons than the intergalactic medium (IGM) requires~\cite{Munoz:2024fas}, how clumpy the ionized gas must be to balance them~\cite{Austin:2025hxd}, and about how stars form at such high $z$. The proposed explanations for the excess of bright galaxies include a higher star-formation efficiency, for example from feedback-free starbursts~\cite{Dekel2023,Li2024,Harikane2023,Ceverino2024,Feldmann:2024kwz}; strongly bursty star formation~\cite{Mason2023,MirochaFurlanetto2023,Shen2023,Sun2023,Kravtsov:2024tmk,Gelli2024}; a top-heavy initial mass function~\cite{Harikane2023,Yung2024} (but see Ref.~\cite{Cueto2024}); a lower dust attenuation~\cite{Ferrara2023,Fiore2023}; and a contribution from active galactic nuclei~\cite{Hegde:2024kph}. Explanations for the increased burstiness, instead, range from the delay between star formation and supernova feedback~\cite{FurlanettoMirocha2022,Pallottini:2023yqg}, and the failure of the equilibrium between gas self-gravity and stellar feedback in the shallow potential wells of low-mass, high-$z$ galaxies~\cite{FaucherGiguere2018,Hopkins2014,Sparre2017,Orr2019}, to fluctuations in the gas supply during halo accretion and merger events~\cite{Tacchella2016,Tacchella2020}.

\begin{figure*}
    \centering
    \includegraphics[width=\linewidth]{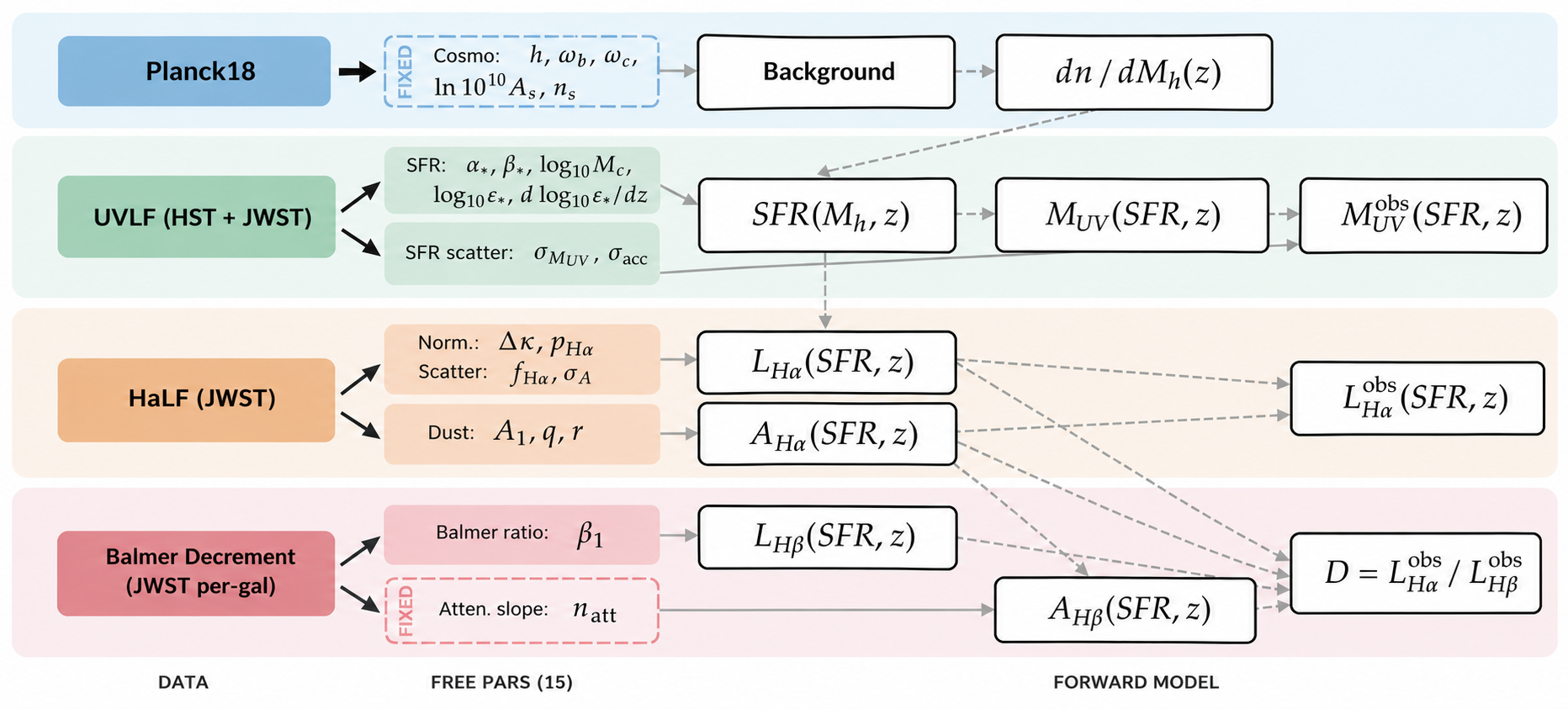}
    \caption{Schematic of our analysis. {\it Left:} datasets. {\it Centre:} $15$ free parameters, grouped by sector, and quantities held fixed (dashed boxes): Planck~2018 cosmology and attenuation curve index, $n_{\rm att}$. {\it Right:} forward model. The halo mass function sets the halo abundance; the star-formation model maps each halo onto SFR, Eq.~\eqref{eq:sfr}, with a scatter that grows with redshift, Eq.~\eqref{eq:sigacc}. The SFR sets the UV magnitude, Eq.~\eqref{eq:muv}, and the intrinsic H$\alpha$ luminosity, Eq.~\eqref{eq:lha}. The H$\alpha$ attenuation, Eq.~\eqref{eq:aha}, gives the observed H$\alpha$ luminosity and, through $n_{\rm att}$, the H$\beta$ attenuation; together with the intrinsic Balmer ratio, these set the decrement $D$, Eq.~\eqref{eq:dec}. The UV attenuation is fixed by the IRX\,-\,$\beta$ relation, Eq.~\eqref{eq:auv}, and removed from the data before the fit. Solid arrows show where parameters enter, dashed the model dependencies. All parameters are fitted jointly to all data.}
    \label{fig:summary}
\end{figure*}

All current \JWST\ measurements, however, come from small fields, where cosmic variance is large and different surveys can disagree~\cite{Willott2024}. Two surveys will soon extend them in complementary directions. Roman~\cite{STScI_HLWAS,Zasowski:2025gki}, launched in August 2026, will measure the rest-frame UVLF over areas no current facility can reach, capturing the rare bright galaxies and massive halos missed in small fields~\cite{Bagley2026}. SPHEREx~\cite{SPHEREx:2014bgr,Bock:2025ijl}, launched in March 2025, will instead use line-intensity mapping (LIM, see Refs.~\cite{Kovetz:2017agg,Bernal:2022jap,Chang:2026ake} for reviews) to measure the aggregate H$\alpha$ emission of the whole galaxy population, including galaxies too faint to be detected individually; it will also map H$\beta$, [O\,\textsc{iii}] and [O\,\textsc{ii}], and measure their cross-correlations~\cite{Gong2017,Ambrose:2026ien}. The two will observe the same population as \JWST, through different observables.

Several works have explored how a galaxy population like the one suggested by \JWST\ would affect other observables, and LIM is a natural candidate. By measuring the aggregate emission of a spectral line without resolving individual sources, LIM captures the whole population: galaxies too faint to be detected individually, hosted by small halos~\cite{Libanore:2022ntl}; star-forming galaxies at high redshift, traced by CO, [C\,\textsc{ii}], [O\,\textsc{iii}], H$\alpha$~\cite{Lidz2011,YangLidz2020,Gong2017}; and, through the 21-cm line, the IGM before and during the EoR~\cite{Furlanetto2006}. 

\noindent
Previous works have shown, for example, that a star-formation efficiency enhanced by feedback-free starbursts may strongly affect the 21-cm signal~\cite{Libanore:2023oxf}. Bursty star formation, in turn, changes the shot noise of LIM~\cite{Kovetz:2026xfs}, the [C\,\textsc{ii}] power spectrum~\cite{Liu:2024fti} and the 21-cm signal~\cite{Lazare:2026hti}; and since H$\alpha$ and the UV continuum respond to star formation on different timescales, their joint statistics, measured in galaxy surveys or in intensity maps, can constrain it at the population level~\cite{SunLidz2023,Sun2025}.

Interpreting this growing and diverse set of observables requires a consistent model of the galaxy population. Models calibrated on the UVLF alone, such as \textsc{gallumi}~\cite{Sabti:2021xvh} and its extensions including lensed~\cite{Sipple:2023tgt,Lazare:2025gha} or \JWST-era~\cite{Nikolic2026,Bregou:2026} data, constrain the star-formation rate of halos, but not their line emission; LIM forecasts, in turn, usually adopt line-luminosity relations calibrated at low redshift~\cite{Gong2017}, or derived from simulations~\cite{Ambrose:2026ien}. To go beyond this, in this paper we build a phenomenological model of star formation, UV and H$\alpha$ emission and dust attenuation, and fit it jointly to the UVLF, \Ha LF and Balmer decrements measured by HST and \JWST. Figure~\ref{fig:summary} summarizes our analysis: each quantity is characterized by a mean and a scatter; combining them consistently, we calibrate $15$ parameters describing the star-formation, line emission and dust sectors. Because the same model predicts what Roman and SPHEREx will observe, we can forecast their constraining power on top of the current posterior with its full covariance, rather than from a separate calibration; we do so by extending the public code \textsc{oLIMpus}~\cite{Libanore:2025wtu} to the model calibrated here. We discuss the implications of our results for the EoR in a companion paper~\cite{Libanore:companion}, and extend the model to other lines in a follow-up study~\cite{Libanore:2027}.

The paper is organized as follows. 
Section~\ref{sec:model} introduces our model, \S\ref{sec:observables} the observables, and \S\ref{sec:data_all} the data. Section~\ref{sec:fit} presents the joint fit and its implications for high-redshift galaxies, and \S\ref{sec:ahead} the forecasts for Roman and SPHEREx. We conclude in \S\ref{sec:conclusions}. The appendices discuss our MCMC runs, and the impact of including lensed UVLF data (Appendix~\ref{app:lensing}), the differences between HST and \JWST\ data (Appendix~\ref{app:hst}), and tests on the H$\alpha$ sector (Appendix~\ref{app:halpha}). Appendices~\ref{app:roman} and~\ref{app:spherex} provide details on the modeling and forecasts for Roman and SPHEREx.


\section{Galaxy model}\label{sec:model}
\vspace*{-.2cm}

In this section, we introduce the phenomenological model used to fit the data. The model maps halo mass and redshift to the star formation rate (SFR), which sets the intrinsic UV magnitude and H$\alpha$ luminosity of the average galaxy. These quantities are then processed through a dust attenuation law to obtain the corresponding observed signals. We treat both intrinsic and dust-attenuated quantities as mean relations around which we allow for scatter. In particular, we introduce prescriptions for the scatter in the halo mass\,-\,SFR relation and in the mapping from SFR to the UV and H$\alpha$ luminosities.

\vspace*{-.4cm}
\subsection{Star formation}
\label{sec:model_backbone}
\vspace*{-.2cm}

We adopt a phenomenological form for the SFR, in which a halo of mass
$M_h$ at redshift $z$ forms stars at
\begin{align}
  \dot M_\star(M_h, z) &= \dot M_h(M_h,z)\, f_{\rm duty}(M_h,z)\,f_\star(M_h,z),
  \label{eq:sfr}\\
\dot M_h(M_h,z) &= \alpha_{\rm acc} M_h (1+z) H(z),
\label{eq:halo_acc}
\end{align}
where $H(z)$ is the Hubble parameter and $\alpha_{\rm acc}=0.79$ is the index of the exponential growth, $M_h\propto e^{-\alpha_{\rm acc}z}$, in agreement with simulations~\cite{Schneider:2020xmf}.
The duty cycle, 
\begin{equation}\label{eq:fduty}
    f_{\rm duty}=\exp\left[{-M_{\rm atom}(z)}/{M_h}\right]    
\end{equation}
switches star formation off below the atomic cooling mass, $M_{\rm atom}(z)=3.3\times 10^7M_\odot[21/(1+z)]^{3/2}$, associated with a virial temperature of $\sim\,10^4\,$K~\cite{Oh:2001ex}.
Finally, following Ref.~\cite{Sabti:2021xvh}, we adopt a double power-law star-formation efficiency with $z$-dependent normalisation,
\begin{equation}
  f_\star = \frac{\Omega_b}{\Omega_m}
  \min\!\left[\frac{2\,\epsilon_\star(z)}
       {(M_h/M_c)^{-\alpha_\star} + (M_h/M_c)^{-\beta_\star}},\ 1\right],
  \label{eq:fstar}
\end{equation}
\begin{equation}
  \log_{10}\epsilon_\star(z) = \log_{10}\epsilon_\star
     + \frac{{\rm d}\log_{10}\epsilon_\star}{{\rm d}z}(z - z_{\rm SFE}).
  \label{eq:eps}
\end{equation}
Here $\Omega_b,\,\Omega_m$ are the baryon and matter density parameters, while $\alpha_\star$ and $\beta_\star$ are the
low- and high-mass slopes of the efficiency, $M_c$ is the characteristic mass,
and $\epsilon_\star$ its normalisation.
The efficiency is pivoted at $z_{\rm SFE}=8$, near the centre of the redshift range the UVLF covers; quoting
${\rm d}\log_{10}\epsilon_\star/{\rm d}z$ about a different anchor would change
$\log_{10}\epsilon_\star$ without changing the model.

\vspace*{-.4cm}
\subsection{Intrinsic UV emission}
\label{sec:model_uvlf}
\vspace*{-.2cm}

The mean intrinsic absolute magnitude follows from the SFR through the far-UV calibration of the Starburst99 model~\cite{Murphy:2011nx,Kennicutt:2012ea},
\begin{equation}
  \langle M_{\rm UV}(M_h,z)\rangle = \mathcal{M}_0 - 2.5\log_{10}
      \left({\dot M_\star}(M_h,z)/{\kappa_{\rm UV}}\right),
  \label{eq:muv}
\end{equation}
with $\mathcal{M}_0 = 51.63$, set by the conversion from the AB zero point, and $\kappa_{\rm UV} = 1.31\times10^{-28}\,\Msun\,{\rm yr^{-1}}/({\rm erg\,s^{-1}Hz^{-1}})$. This value assumes a Salpeter initial mass function (IMF)~\cite{Salpeter:1955it} over $0.1$\,-\,$100\,M_\odot$, and was obtained by converting the Starburst99 calibration, which instead assumes a Kroupa IMF, solar metallicity and constant SFR over $100$~Myr, with the factor $0.67$ of Ref.~\cite{MadauDickinson2014}. The reason behind this choice is consistency: we rely on the same model to fix $\kappa_{\Ha}$ in Eq.~\eqref{eq:lha}, so that the UV and \Ha\ luminosities describe the same stellar population. 
As in \textsc{gallumi}, we keep $\kappa_{\rm UV}$ fixed throughout our analysis. 

\vspace*{-.4cm}
\subsection{Intrinsic H\texorpdfstring{$\alpha$}{alpha} emission}
\label{sec:model_half_int}
\vspace*{-.2cm}

We model the intrinsic H$\alpha$  luminosity as a redshift-independent power law in SFR; setting $s \equiv \lsfr$:
\begin{equation}
  \langle\log_{10} L_{\Ha}\rangle = \log_{10}\kappa_{\Ha} + \Delta\kappa
    + s_p + p_{\Ha}(s - s_p),
  \label{eq:lha}
\end{equation}
with pivot $s_p = 1$, in the middle of the SFR range probed by the \Ha LF and the Balmer decrements (see \S\ref{sec:data_half}), and $\log_{10}\kappa_{\Ha}=41.10$, the \Ha\ calibration of the same Starburst99 model as $\kappa_{\rm UV}$ converted to the Salpeter IMF.
This value of $\kappa_{\Ha}$ coincides with the standard calibration of Ref.~\cite{Kennicutt1998}; on top of it, we introduce two free parameters: $\Delta\kappa$ shifts the normalisation, and $p_{\Ha}$ sets
the slope of the SFR\,-\,H$\alpha$ relation, which is unity by construction in Ref.~\cite{Kennicutt1998}. These parameters implicitly account for uncertainties in the IMF, the ionizing photon production efficiency and the escape fraction of ionizing photons into the IGM, which would shift the H$\alpha$ luminosity from the value expected from Ref.~\cite{Kennicutt1998}.

\vspace*{-.4cm}
\subsection{Dust}
\label{sec:model_dust}
\vspace*{-.2cm}

The UV and H$\alpha$  radiation fields produced in each galaxy are processed by the dust inside it, which attenuates shorter wavelengths more strongly~\cite{Calzetti2000,Cardelli:1989fp}. Here, we introduce two independent parametric relations for the dust effect on the UV continuum on the one hand, and on the nebular \Ha\ line emission on the other.

For the UV continuum, we rely on the IRX\,-\,$\beta$ relation of Ref.~\cite{Meurer1999} as recalibrated by Ref.~\cite{Overzier:2010aa},
\begin{equation}
  A_{\rm UV} = \max\!\left[0,\ 4.54 + 0.2\ln 10\,c^2\sigma_\beta^2 + c\,\langle\beta\rangle\right],
  \label{eq:auv}
\end{equation}
where $c=2.07$, $\langle\beta\rangle$ is the mean UV slope at fixed observed magnitude and $\sigma_\beta=0.34$ its
dispersion~\cite{Bouwens:2011yy}. 
Even though this IRX\,-\,$\beta$ relation is calibrated on local starburst galaxies, it has been shown to be consistent with  measurements from galaxies at $z=4$\,-\,$8$ for an intrinsic slope $\beta_0=-2.3$~\cite{Bowler2024}. 

For the mean slope $\langle\beta(z, M_{\rm UV})\rangle$ we follow Ref.~\cite{Trenti:2014hka} up to $z=8$: linear in $M_{\rm UV}$ brightward of $M_{\rm UV}=-19.5$ and approaching $\beta=-2.33$ exponentially faintward of it, with slope and value at $-19.5$ taken from the tabulation of Ref.~\cite{Bouwens:2013hxa}. At $z\geq9$ we use the slopes that \JWST\ measures directly~\cite{Cullen2024}: $\langle\beta\rangle=\beta_{19}(z)-0.15\,(M_{\rm UV}+19)$, with $\beta_{19}(z)$ interpolated linearly between the values measured over $7.5<z<12$, and held constant beyond.
The two prescriptions give the same $\beta_{19}$ at $z=8$ and $z=9$, and we interpolate linearly between them.

As in \textsc{gallumi}~\cite{Sabti:2021xvh}, we fix the dust attenuation and use it to deredden the
measured magnitudes before the fit, so that the model is compared to intrinsic
$M_{\rm UV}$ throughout. We apply the same correction, a function of $z$ and $M_{\rm UV}$, to every UVLF dataset, because it describes the attenuation at rest-frame $1500$~\AA. This is a property of the galaxies, not of the instrument that observes them: at a given redshift and rest-frame $1500$~\AA\ magnitude, galaxies selected by HST or by \JWST\ should have the same mean UV slope. In Appendix~\ref{app:hst} we further discuss the effect of the UV dust correction on our conclusions.

By contrast, since dust attenuation for \Ha\ is less known, we implement it with free parameters fitted in our analysis, and define the observed \Ha\ luminosity as
\begin{equation}     
L_{\Ha}^{\rm obs}=L_{\Ha}\,10^{-0.4A_{\Ha}} .  
\label{eq:LHa_obs}
\end{equation}
We assume an \Ha\ attenuation linear in $s\equiv\lsfr$ and in $z$, floored at zero:
\begin{equation}  
A_{\Ha} = \max\!\left[0,\ A_1 + q(s - s_d) + r(z - z_{\rm piv})\right].  
\label{eq:aha}
\end{equation}
The slope $q$ is expressed in magnitudes per dex of SFR, which makes it comparable to the slope of $A_{\rm UV}$ in Eq.~\eqref{eq:auv}, once expressed in the same units. We set $z_{\rm piv}=5$ and the SFR pivot $s_d = 1$, in analogy with $s_p$ in \S\ref{sec:model_half_int}.

\vspace*{-.4cm}
\subsection{Scatter}
\label{sec:model_scatter_uv}
\vspace*{-.2cm}

While the previous sections describe mean relations, our model also allows for scatter around the $M_h$\,-\,SFR relation, which the UVLF constrains, and around
the SFR\,-\,$L_{\Ha}$ and attenuation relations of the H$\alpha$  sector. Table~\ref{tab:scatter} summarises the quantities involved.

\vspace*{-.4cm}
\subsubsection{$M_h$\,-\,SFR scatter}
\vspace*{-.2cm}
Since the SFR-to-$M_{\rm UV}$ conversion is fixed, the $M_h$\,-\,SFR scatter translates directly into scatter in Eq.~\eqref{eq:muv}. We allow this scatter to grow with $z$, tying that growth to the specific halo
accretion rate, Eq.~\eqref{eq:halo_acc}:
\begin{equation}
  \tilde{\sigma}_{M_{\rm UV}}(z) =
  \sqrt{\sigma_{M_{\rm UV}}^2 + \sigma_{\rm acc}^2\, \left(\frac{(1+z)H(z)}{(1+z_{\rm piv})H(z_{\rm piv})}\right)^{2}},
  \label{eq:sigacc}
\end{equation}
with $z_{\rm piv}=5$, $\sigma_{M_{\rm UV}}$ the redshift-independent term and
$\sigma_{\rm acc}$ the excess dispersion at $z_{\rm piv}$, added in quadrature; we set a floor at $\tilde{\sigma}_{M_{\rm UV}}(z)\geq\sigma_{\rm floor}=0.05$~mag. In dex of SFR, the same scatter is $\sigma_s(z)\equiv\tilde{\sigma}_{M_{\rm UV}}(z)/2.5$. While we adopt only this formulation, the interested reader can check Ref.~\cite{Bregou:2026} for a broader discussion. 

\begin{table}[t]
\centering
\caption{Quantities entering the scatter of our model (\S\ref{sec:model_scatter_uv}), and the relation each one refers to. The slopes $p_{\Ha}$ and $q$ are those of Eqs.~\eqref{eq:lha} and~\eqref{eq:aha}.}
\label{tab:scatter}
\setlength{\tabcolsep}{3.5pt}
\begin{ruledtabular}
\begin{tabular}{llc}
Symbol & Meaning & Relation \\
\hline
\multicolumn{3}{l}{\emph{Free parameters}}\\
$\sigma_{M_{\rm UV}}$ & $z$-independent scatter [mag] & $M_h$\,-\,$M_{\rm UV}$ \\
$\sigma_{\rm acc}$ & excess scatter at $z_{\rm piv}$ [mag] & $M_h$\,-\,$M_{\rm UV}$ \\
$f_{\Ha}$ & \Ha-specific scatter factor & SFR\,-\,$L_{\Ha}$ \\
$\sigma_A$ & dispersion of $A_{\Ha}$ [mag] & $L_{\Ha}$\,-\,$L_{\Ha}^{\rm obs}$ \\
\hline
\multicolumn{3}{l}{\emph{Derived}}\\
$\tilde\sigma_{M_{\rm UV}}(z)$ & total scatter [mag] & $M_h$\,-\,$M_{\rm UV}$ \\
$\sigma_s(z)$ & $\tilde\sigma_{M_{\rm UV}}/2.5$ [dex] & $M_h$\,-\,SFR \\
$X$ & $A_{\Ha}$ before the floor [mag] & $L_{\Ha}$\,-\,$L_{\Ha}^{\rm obs}$ \\
$p_{\rm eff}$ & slope of $L_{\Ha}^{\rm obs}$ in SFR & SFR\,-\,$L_{\Ha}^{\rm obs}$ \\
${\rm sd}(A)$ & scatter of $\max(0,X)$ [mag] & $L_{\Ha}$\,-\,$L_{\Ha}^{\rm obs}$ \\
$P(A_{\Ha}{>}0)$ & fraction with $A_{\Ha}>0$ & $L_{\Ha}$\,-\,$L_{\Ha}^{\rm obs}$ \\
$s_X$ & width of $X$ at fixed $M_h$ [mag] & $L_{\Ha}$\,-\,$L_{\Ha}^{\rm obs}$ \\
\hline
\multicolumn{3}{l}{\emph{Fixed}}\\
$\sigma_{\rm floor}$ & floor on $\tilde\sigma_{M_{\rm UV}}$ ($0.05$~mag) & $M_h$\,-\,$M_{\rm UV}$ \\
$z_{\rm piv}$ & pivot redshift ($5$) & $M_h$\,-\,$M_{\rm UV}$ \\
\end{tabular}
\end{ruledtabular}
\end{table}

\vspace*{-.4cm}
\subsubsection{$L^{\rm obs}_{\Ha}$\,-\,SFR scatter}
\vspace*{-.2cm}
For \Ha, we need the scatter of the observed luminosity at fixed halo mass. This requires three steps:
\begin{enumerate}
    \item propagate the $M_h$\,-\,SFR scatter to $L_{\Ha}^{\rm obs}$, through an effective slope $p_{\rm eff}$ that combines those of the SFR\,-\,$L_{\Ha}$ relation and of the dust attenuation;
    \item multiply it by $f_{\Ha}$, which lets the line scatter differ from the UV one, absorbing any dispersion intrinsic to the SFR\,-\,$L_{\Ha}$ relation (e.g.,~due to the different timescales tracked by the two tracers);
    \item add the scatter ${\rm sd}(A)$ of the dust attenuation.
\end{enumerate}
Together, they give
\begin{equation}
\begin{aligned}
  \sigma_{\Ha}^2 &=
  \left[f_{\Ha}\, p_{\rm eff}\, \sigma_s(z)\right]^2
  + \left[0.4\,{\rm sd}(A)\right]^2 ,
  \\
    p_{\rm eff} &= p_{\Ha} - 0.4\,q\,P(A_{\Ha}>0).
  \label{eq:sigline}
\end{aligned}
\end{equation}
We assume a dispersion $\sigma_A$ of the attenuation around Eq.~\eqref{eq:aha}. Since $A_{\Ha}$ is floored at zero, $A_{\Ha}=\max(0,X)$, with $X$ the argument of Eq.~\eqref{eq:aha} before the floor, and ${\rm sd}(A)$ is the standard deviation of a censored Gaussian:\footnote{The central value we use, $\max(0,X)$, is the median of the censored distribution; $A_1$ is the
median attenuation at the pivot.}
\begin{equation}
  \frac{{\rm sd}(A)}{\sigma_A} = \sqrt{(a^2+1)\Psi(a) + a\psi(a)
       - \left[a\Psi(a) + \psi(a)\right]^2},
  \label{eq:sdtrunc}
\end{equation}
where $a = {X}/{\sigma_A}$, and $\Psi$ and $\psi$ are the normal cumulative distribution function and probability density function. The dispersion ${\rm sd}(A)$ tends to
$\sigma_A$ above the switch-on, equals $0.584\sigma_A$ at it, and falls to
zero below, where every galaxy is dust free. 

Finally, to compute $p_{\rm eff}$ we rely on the derivative of the mean relation. This, however, bends where the dust switches on: above the switch-on the slope is $p_{\Ha}-0.4q$, below it $p_{\Ha}$. Because the galaxies at a given halo mass scatter in SFR, those near the switch-on straddle the bend. To keep the relation smooth in $M_h$, we weight $p_{\rm eff}$ by the fraction of galaxies above the switch,
\begin{equation}
\begin{aligned}
  P(A_{\Ha}>0) &= \frac{1}{2}\left[1+{\rm erf}\!\left(\frac{X}{\sqrt{2}\,s_X}\right)\right],\\
  \qquad s_X^2 &= \left[q\,\sigma_s(z)\right]^2 + \sigma_A^2 ,
\end{aligned}
  \label{eq:pswitch}
\end{equation}
where $s_X$ is the dispersion of $X$ at fixed halo mass.
Section~\ref{sec:fit} calibrates all the scatter parameters on data.


\vspace*{-.4cm}
\section{Observables}
\label{sec:observables}
\vspace*{-.2cm}

In this section, we summarize how the three observables of our analysis are modelled: the UVLF, the \Ha LF and the Balmer decrement. We also explain how we compare these observables with the data described in \S\ref{sec:data_all}.

\vspace*{-.4cm}
\subsection{The UV luminosity function}
\label{sec:obs_uvlf}
\vspace*{-.2cm}

We model the UVLF by convolving the halo mass function (HMF) with a
Gaussian distribution in $M_{\rm UV}$ at fixed halo mass (log-normal in SFR), centred on Eq.~\eqref{eq:muv} and with dispersion $\tilde{\sigma}_{M_{\rm UV}}(z)$ from Eq.~\eqref{eq:sigacc},
\begin{equation}
\begin{aligned}
    \Phi_{\rm UV}(M_{\rm UV},z)=&\frac{1}{\sqrt{2\pi}\,\tilde{\sigma}_{M_{\rm UV}}(z)}\int dM_h\frac{dn}{dM_h}(z)\\
    &\times\exp\left[-\frac{(M_{\rm UV}-\langle M_{\rm UV}(M_h,z)\rangle)^2}{2\tilde{\sigma}_{M_{\rm UV}}^2(z)}\right],
\end{aligned}
\label{eq:uvlf}
\end{equation}
where the HMF parameters are calibrated in Ref.~\cite{Sheth:1999mn}. We compute $\sigma(M)$ from the linear power
spectrum of \textsc{class}~\cite{Blas:2011rf}.
In the analysis, each data point is compared with Eq.~\eqref{eq:uvlf} averaged over its magnitude bin. Because the model predicts intrinsic magnitudes, we follow \textsc{gallumi} and define the bins on the dereddened
data: the centre and edges of each bin are shifted by $A_{\rm UV}$, Eq.~\eqref{eq:auv}, and $\Phi_{\rm UV}$ and its error are rescaled by the ratio of the observed
to the dereddened bin width.
The model is evaluated at the redshift quoted for each bin, except for the photometric
bins of Ref.~\cite{Donnan2024}, over which it is averaged with weights given by the comoving volume element ${\rm d}V/{\rm d}z\propto\chi^2(z)/E(z)$, with $\chi$ the comoving distance and $E(z)=[\Omega_m(1+z)^3+1-\Omega_m]^{1/2}$, normalised to unit integral over each window.

\vspace*{-.4cm}
\subsection{The H$\alpha$  luminosity function}
\label{sec:model_half}
\vspace*{-.2cm}

The \Ha LF is modelled in analogy to the UVLF, by convolving the HMF with a log-normal distribution in $L_{\Ha}$ at fixed halo mass, of width $\sigma_{\Ha}$, Eq.~\eqref{eq:sigline}, and averaging it over each luminosity bin. However, unlike the
UVLF, we do not correct the data for dust but attenuate the model: the log-normal is centred on the observed mean luminosity
$\langle\log_{10}L_{\Ha}^{\rm obs}\rangle$ from Eq.~\eqref{eq:LHa_obs}, so that the published $\log_{10}L_{\Ha}^{\rm obs}$ bins and
their widths are unchanged. Every bin is averaged over its redshift window with
weights ${\rm d}V/{\rm d}z$.

Two properties of the log-normal convolution are worth noting.
First, the mean luminosity per halo
exceeds the median by a factor $\exp[(\ln 10\,\sigma_{\Ha})^2/2]$.
Second, luminosities above those corresponding to the peak of $\dot M_\star(M_h)$ are reached only through the scatter, not by the mean relation.

\vspace*{-.4cm}
\subsection{The Balmer decrement}
\label{sec:model_dec}
\vspace*{-.2cm}

The Balmer decrement is defined as the ratio between the observed H$\alpha$ and \Hb\ luminosities, $D\equiv L^{\rm obs}_{\Ha}/L^{\rm obs}_{\Hb}$. Both \Ha\ and \Hb\ are produced by recombination in the same ionized gas, so their intrinsic luminosities are tied by the Case~B ratio. 
We model the decrement as
\begin{equation}
\begin{aligned}
  \log_{10} D({\rm SFR},z) =& \log_{10}\!\left[R_0 + \beta_1 (z - z_{\rm piv})\right]\\
   &+ 0.4\,(r_{\rm H\beta}-1)\,A_{\Ha}({\rm SFR},z),  \label{eq:dec}
\end{aligned}
\end{equation}
with $r_{\rm H\beta}\equiv A_{\Hb}/A_{\Ha}=(\lambda_{\Hb}/\lambda_{\Ha})^{-n_{\rm att}}$ the ratio of the attenuations of the two lines for a nebular attenuation curve $A_\lambda\propto\lambda^{-n_{\rm att}}$, whose index we fix to $n_{\rm att}=1.177$, matching the curve of Ref.~\cite{Cardelli:1989fp} (Appendix~\ref{app:halpha} lets it vary), $R_0=2.86$ the standard Case~B ratio at
$T_e=10^4$~K and $n_e=10^2$~cm$^{-3}$~\cite{Osterbrock2006}, and $\beta_1$ a free
linear trend absorbing the temperature and density dependence at these redshifts, so that the ratio between the intrinsic luminosities of the two lines is $R_{\rm int}(z)\equiv R_0+\beta_1(z-z_{\rm piv})$, with $z_{\rm piv}=5$ as in Eq.~\eqref{eq:aha}.
Finally, since inside each galaxy, whatever sets the number of ionizing photons absorbed by the gas scales both lines by the same factor, the ratio in Eq.~\eqref{eq:dec} does not depend on $\log_{10}\kappa_{\Ha}$, $\Delta\kappa$ and $p_{\Ha}$ of Eq.~\eqref{eq:lha}. The decrement still depends on the SFR, but only through $A_{\Ha}$.

The decrement data are measurements of individual galaxies, each with its own SFR and redshift. We compare each of them with Eq.~\eqref{eq:dec} evaluated at the galaxy's SFR and $z$, through a Gaussian in $\log_{10}D$ whose variance has three contributions,
\begin{equation}
\begin{aligned}
  \sigma_{\log D}^2 &= \left[0.4\,(r_{\rm H\beta}-1)\,{\rm sd}(A)\right]^2\\
   &+\left[0.4\,(r_{\rm H\beta}-1)\,q\,P(X>0)\,
      \sigma_{\rm SFR}\right]^2\\
   &+ \sigma_{\rm meas}^2.
  \label{eq:sigdec}
\end{aligned}
\end{equation}
The first is the intrinsic scatter of the attenuation around Eq.~\eqref{eq:aha}, obtained by converting the dispersion $\sigma_A$ into the standard deviation ${\rm sd}(A)$ of the censored Gaussian, Eq.~\eqref{eq:sdtrunc}, and propagating it to $\log_{10}D$ through Eq.~\eqref{eq:dec}. 
The second is the uncertainty on the galaxy's SFR, $\sigma_{\rm SFR}$: an error on the SFR moves $A_{\Ha}$ along the attenuation law by $q$ magnitudes per dex. This only happens if the galaxy is above the switch-on, hence the factor $P(X>0)$, which has the form of Eq.~\eqref{eq:pswitch}; since here $X$ is uncertain because of the error on the measured SFR, rather than because of the $M_h$\,-\,SFR scatter, in this case the dispersion is $s_X^2=(q\,\sigma_{\rm SFR})^2+\sigma_A^2$. We adopt $\sigma_{\rm SFR}=0.3$~dex, the median SFR uncertainty estimated by Ref.~\cite{Sandles2024}, for all galaxies. Finally, the third term is the measurement error, $\sigma_{\rm meas}$, taken from the published per-object errors where available and set to $20\%$ of $D$ otherwise.


\begin{table*}[ht!]
\centering
\caption{Datasets. ``Fitted'' marks the likelihood inputs of the baseline
configuration; the remainder are validation samples.}
\label{tab:datasets}
\begin{ruledtabular}
\begin{tabular}{lllcc l}
Observable & Source & Survey / field & Redshift & Rows & Role \\
\hline
UVLF        & \citet{Bouwens2021}    & HST legacy fields        & $4$\,-\,$8\,(10)$ & 51 & fitted\,(Appendix~\ref{app:hst}) \\
UVLF        & \citet{Donnan2024}     & PRIMER, JADES, NGDEEP    & $8.5$\,-\,$13.5$ & 28 & fitted \\
UVLF        & \citet{Bouwens:2022ojz}    & HFF, 6 clusters (lensed) & $3.8$, $4.9$ & 18 & Appendix~\ref{app:lensing} \\
UVLF        & \citet{Atek2026}       & GLIMPSE, Abell~S1063 (lensed) & $7.0$ & 7 & Appendix~\ref{app:lensing} \\
\Ha LF      & \citet{CoveloPaz2025}  & FRESCO $+$ CONGRESS, GOODS & $4.45$\,-\,$6.15$ & 14 & fitted \\
\Ha LF      & \citet{Fu2025}         & MAGNIF, 4 clusters (lensed) & $4.5$, $6.3$ & 7 & fitted \\
Balmer dec.  & \citet{Sandles2024}    & JADES, GOODS-S           & $4$\,-\,$7$ & 51 & fitted \\
Balmer dec.  & \citet{Tsujita2025}    & ALPINE/CRISTAL $+$ NIRSpec IFU & $4.4$\,-\,$5.7$ & 17 & fitted \\
\end{tabular}
\end{ruledtabular}
\end{table*}

\section{Data}
\label{sec:data_all}
\vspace*{-.2cm}

Table~\ref{tab:datasets} summarises all datasets included in the likelihood in \S\ref{sec:fit}, together with those held out for validation. We briefly describe their properties in the following subsections, referring the reader to the cited papers for a more comprehensive discussion.
We choose our datasets so that, where possible, they do not overlap, to avoid double counting or covariance; where this is not possible, we deal with the overlaps as discussed in \S\ref{sec:data_covariance}.  

On top of what \S\ref{sec:data_uvlf} and~\S\ref{sec:data_half} describe, as in \textsc{gallumi} for each LF we account for the change in comoving volume and luminosity distance between our reference cosmology and the one adopted in the survey release. Moreover, since published uncertainties
on these LFs frequently omit known systematics (e.g.,~cosmic variance, the spread of magnification models, completeness), we impose a
fractional floor of $20\%$ on blank-field points and $30\%$ on lensed points, applied per dataset. 

\vspace*{-.4cm}
\subsection{The UV luminosity function}
\label{sec:data_uvlf}
\vspace*{-.2cm}

Two blank-field determinations enter the likelihood. The \citet{Bouwens2021} dataset covers $3.8 < z < 10$ from HST legacy imaging and supplies the low-redshift anchor; 
\citet{Donnan2024} covers $8.5 < z < 13.5$ from three Cycle-1 \JWST\ imaging programmes,
totalling $\approx370$~arcmin$^2$ and reaching $5\sigma$ depths of $\approx30$~AB. We use its four redshift bins, with lower edges $z=$\{$8.5$, $9.5$, $10.5$, $11.5$\}, and its $0.5$~mag magnitude bins.
The two datasets overlap at $z=9$, where they are in agreement with each other, and at $z=10$, where the JWST UVLF is higher at matched magnitude (Fig.~\ref{fig:uvlf}). In these bins we rely only on the more recent JWST results; Appendix~\ref{app:hst} discusses how using HST data up to $z=10$ affects our results.

Two lensed UV samples are available: \citet{Bouwens:2022ojz} using HST at $z_{\rm eff}=\{3.8,4.9\}$, and the GLIMPSE programme of \citet{Atek2026} using JWST. 
Both are held out of the baseline for the reasons given in Appendix~\ref{app:lensing}, where we test the effect of including them on our results.

\vspace*{-.4cm}
\subsection{The H\texorpdfstring{$\alpha$}{alpha} luminosity function}
\label{sec:data_half}
\vspace*{-.2cm}

\citet{CoveloPaz2025} identified $\sim1000$ \Ha\ emitters using JWST, and measured the blank-field \Ha LF in three windows: $3.8<z<5.1$, $4.9<z<5.7$, $5.7<z<6.6$. 

We also include the MAGNIF survey of \citet{Fu2025}, which reaches H$\alpha$ luminosities roughly an order of magnitude fainter using lensed fields. We decided to keep this survey in our baseline since the luminosities it reaches are comparable with those of the blank-field UVLFs. 

From both datasets, we exclude points brighter than $\log_{10}(L_{\Ha}/{\rm erg\,s^{-1}})=43.0$, to prevent samples being increasingly contaminated by AGN, which our model does not describe. We test this choice in Appendix~\ref{app:halpha}.

\vspace*{-.4cm}
\subsection{The Balmer decrement}
\label{sec:data_dec}
\vspace*{-.2cm}

\citet{Sandles2024} provide $51$ galaxies at $z=4$\,-\,$7$ observed with \JWST, correcting H$\alpha$ for the blended $\NII$ doublet, and estimate the SFR of each galaxy by fitting the stellar continuum, assuming a Chabrier IMF. 
We adopt a flat $20\%$ fractional error on each galaxy.

Moreover, other JWST Balmer decrements are provided by \citet{Tsujita2025}; by their account, the sample is biased toward the massive end of the population. We use the 17 non-flagged $A_{V,\rm neb}$ values collected in their Table~2, excluding the one (VC-5100541407b) with a decrement well below Case~B, which is unreachable by our model. We recover the decrements from their own conversion, and we use their per-object uncertainties, symmetrised in $\log_{10}D$. Two caveats apply to this sample: first, its SFRs are SED-derived and refer to a $\sim100$~Myr timescale, against the $\sim10$~Myr of Ref.~\cite{Sandles2024}. Second, its values are tabulated for two star-formation histories, parametric and non-parametric, which differ by up to $0.45$~dex over the $17$ components. We assume the parametric one as our baseline, and verify that this choice does not affect our conclusions (see Appendix~\ref{app:halpha}).

Finally, even after converting the SFRs of both decrement samples to the Salpeter IMF used in our model, a residual offset may remain, since they come from SED fitting rather than from the Starburst99 calibration we rely on. We do not propagate it further, for two reasons. First, our fit is only weakly sensitive to how these SFRs are derived, as the test in Appendix~\ref{app:halpha} shows. Second, since the decrement depends on the SFR only through $A_{\Ha}$, a constant offset would be largely absorbed by $A_1$ in Eq.~\eqref{eq:aha} and, through the \Ha LF, by $\Delta\kappa$.

\subsection{Overlapping data}
\label{sec:data_covariance}
\vspace*{-.2cm}

The likelihood treats every dataset as independent, so we choose the data to keep any two fitted LFs from counting the same galaxies twice. We remove the overlaps by construction and the ones that remain are the following.
\begin{itemize}
\item{\bf HST and JWST UVLFs.} The compilation of Ref.~\cite{Bouwens2021} covers the HUDF, the Hubble Frontier Field and all five CANDELS fields, and therefore the same sky regions as the PRIMER, JADES and NGDEEP imaging behind Ref.~\cite{Donnan2024}. We use only the HST data at $z<8.5$ and only the JWST data above this redshift, so the two cover disjoint redshift ranges.

\item{\bf \Ha LFs.} Ref.~\cite{CoveloPaz2025} measures the \Ha LFs from CONGRESS (GOODS-North, $3.8<z<5.1$) and FRESCO (GOODS-North and -South, $4.9<z<6.6$) data, whose windows overlap at $4.9<z<5.1$ in GOODS-North: emitters there can enter both the $z\simeq4.45$ and the $z\simeq5.3$ LF. The overlap covers $0.2$ in redshift and half of the FRESCO area, and we keep both windows as published.

\item{\bf UVLFs and \Ha LFs.} The HST compilation also covers the GOODS-North and GOODS-South fields used by Ref.~\cite{CoveloPaz2025}. The two count the same galaxies in different tracers, which the model predicts jointly from the same halos, so their errors should be correlated. We do not model this correlation: the shared area is only $\simeq11\%$ of the HST compilation~\cite{Bouwens2021}, and the $20\%$ error floor sets the error of half of the HST points we fit, so the information counted twice should be small.

\item{\bf Lensed fields.} Ref.~\cite{Bouwens:2022ojz} measures the lensed UVLF at $z\sim2$\,-\,$9$ behind the six Hubble Frontier Field (HFF) clusters. One of them is the field of GLIMPSE~\cite{Atek2026} at $6<z<9$: at $z\gtrsim6$ the two samples would partly count the same lensed volume, so we use only the $z\sim4$ and $z\sim5$ bins of Ref.~\cite{Bouwens:2022ojz} (those at $z\sim2$\,-\,$3$ lie below the redshift range of our model). Four of the HFF clusters are also observed by MAGNIF, which measures the \Ha LF: at $z\simeq4.5$ this overlap correlates the lensed UV and H$\alpha$ data in the same way as the blank-field UVLFs and \Ha LFs discussed above. Since the lensed UVLFs are not part of our baseline fit, we do not model this further.

\item{\bf Balmer decrements.} The galaxies of Ref.~\cite{Sandles2024} are spectroscopic targets in GOODS-South at $z=4$\,-\,$7$, while those of Ref.~\cite{Tsujita2025} lie in COSMOS at $z=4.4$\,-\,$5.7$. Both the fields and redshifts of these samples are also covered by the LFs. However, the decrement enters galaxy by galaxy at its own SFR, independently of number densities, so sharing galaxies with the LFs does not correlate their errors.
\end{itemize}


\vspace*{-.4cm}
\section{The joint fit}
\label{sec:fit}
\vspace*{-.2cm}

\begin{table*}[ht!]
\centering
\caption{The 15 sampled parameters: prior, joint posterior, and
posterior width relative to a flat prior over the same range. A ratio $<0.2$ indicates a well-constrained direction, $>0.5$ a prior-dominated direction.
$n_{\rm att}$ is fixed but listed for completeness.}
\label{tab:posterior}
\begin{ruledtabular}
\begin{tabular}{llccl}
Parameter & Meaning & Prior & Joint posterior median & $\sigma_{\rm post}/\sigma_{\rm flat}$ \\
\hline
\multicolumn{5}{l}{\emph{Star-formation backbone}}\\
$\alpha_\star$        & low-mass slope of the SFE      & $[0,3]$   & $+0.573^{+0.040}_{-0.035}$ & $0.05$ \\
$\beta_\star$         & high-mass slope of the SFE     & $[-3,0]$  & $<-0.9$ ($95\%$) & $0.73$ \\
$\log_{10}\epsilon_\star$ & SFE normalisation          & $[-4,1]$  & $-1.177^{+0.094}_{-0.095}$ & $0.07$ \\
${\rm d}\log_{10}\epsilon_\star/{\rm d}z$ & its redshift evolution & $[-0.5,0.5]$ & $-0.099^{+0.013}_{-0.013}$ & $0.05$ \\
$\log_{10}(M_c/\Msun)$ & characteristic halo mass               & $[7,15]$  & $+11.931^{+0.078}_{-0.082}$ & $0.04$ \\
$\sigma_{M_{\rm UV}}$ & $z$-independent scatter [mag] & $[0.001,3]$ & $+0.746^{+0.129}_{-0.144}$ & $0.17$ \\
$\sigma_{\rm acc}$    & excess scatter at $z_{\rm piv}=5$ [mag] & $[0,3]$   & $+0.238^{+0.020}_{-0.021}$ & $0.02$ \\
\hline
\multicolumn{5}{l}{\emph{H$\alpha$  and dust}}\\
$\Delta\kappa$ [dex]  & H$\alpha$  normalisation        & $[-1.5,1.5]$ & $-0.109^{+0.105}_{-0.154}$ & $0.16$ \\
$p_{\Ha}$             & H$\alpha$\,-\,SFR slope           & $[0.3,2]$ & $+1.193^{+0.088}_{-0.082}$ & $0.18$ \\
$f_{\Ha}$             & line scatter multiplier        & $[0,5]$   & $+1.176^{+0.478}_{-0.401}$ & $0.32$ \\
$A_1$ [mag]           & $A_{\Ha}$ at $\lsfr=1$         & $[0,5]$ & $<+0.295$ ($95\%$) & $0.06$ \\
$q$ [mag\,dex$^{-1}$] & its SFR slope                  & $[0,5]$   & $+0.724^{+0.269}_{-0.250}$ & $0.18$ \\
$r$ [mag\,$z^{-1}$]   & its redshift slope             & $[-1,1]$  & $-0.166^{+0.144}_{-0.162}$ & $0.27$ \\
$\sigma_A$ [mag]      & scatter of $A_{\Ha}$           & $[0,2]$   & $<+0.351$ ($95\%$) & $0.19$ \\
$\beta_1$             & intrinsic decrement trend      & $[-0.2,0.2]$ & $+0.013^{+0.089}_{-0.091}$ & $0.74$ \\
\hline
$n_{\rm att}$         & attenuation-curve index        & held at Ref.~\cite{Cardelli:1989fp}     & $1.177$                    & --- \\
\end{tabular}
\end{ruledtabular}
\end{table*}

In our analysis, we extend the \textsc{gallumi} framework to include the JWST-era UVLF data, as well as the \Ha LF and the Balmer decrement datasets described in \S\ref{sec:data_all}. Table~\ref{tab:runs} in Appendix~\ref{app:lensing} summarises all of the MCMC runs and tests we performed, which are also discussed in the other appendices.
We consider the datasets to be independent, so we can express the log-likelihood as the sum
\begin{equation}
  \ln\mathcal{L} = \ln\mathcal{L}_{\rm UV} + \ln\mathcal{L}_{\Ha}
                 + \ln\mathcal{L}_{D}.
  \label{eq:lnL}
\end{equation}
For both $X=\{\rm UV,H\alpha\}$ LFs we treat the bins as independent and, since the published errors are asymmetric, use the expression of Ref.~\cite{Barlow:2004wg}:
\begin{equation}
\begin{aligned}
  -2\ln\mathcal{L}_{X} &= \sum_i
  \left[\frac{\bar\Phi_X(x_i,z_i)-\Phi_i}{\sigma_i}\right]^2,
  \\ \mathrm{with}\quad \sigma_i &= \begin{cases}\sigma_i^{+} & \bar\Phi_X > \Phi_i\\ \sigma_i^{-} & \bar\Phi_X \leq \Phi_i\end{cases}
  \label{eq:chi2lf}
\end{aligned}
\end{equation}
with $x_i$ the bin centre in $M_{\rm UV}$ or $\log_{10}L_{\Ha}$ and
$\bar\Phi_X$ the model averaged over the luminosity bin and over the redshift window as described in
\S\ref{sec:obs_uvlf} and \S\ref{sec:model_half}. 

\noindent
Each side is floored at a
fraction of the measurement,
\begin{equation}
  \sigma_i^{\pm} = \max\left(\sigma_i^{\pm,{\rm pub}},\, f_{\rm min}\,\Phi_i\right),
  \label{eq:errfloor}
\end{equation}
$f_{\rm min}=\{0.2,0.3\}$ for \{blank, lensed\}-fields respectively.

The Balmer decrement enters galaxy by galaxy, with a likelihood that is Gaussian in
$\log_{10}D$,
\begin{equation}
\begin{aligned}
  -2\ln\mathcal{L}_{D} = \sum_j& \biggl[
  \frac{\left(\log_{10}D_j - \log_{10}D(z_j,s_j)\right)^2}{\sigma_{\log D,j}^2}
  \\
  &+ \ln\left(2\pi\,\sigma_{\log D,j}^2\right)\biggr],
\end{aligned}
  \label{eq:lnLdec}
\end{equation}
where $\log_{10}D(z_j,s_j)$ is Eq.~\eqref{eq:dec} evaluated at the measured
redshift and SFR of galaxy $j$, and $\sigma_{\log D,j}$ follows
Eq.~\eqref{eq:sigdec}. Unlike the LFs, whose errors are fixed
by the data, here the variance depends on $\sigma_A$ and $q$: the normalisation term (on the second line)
must then be kept; without it, inflating $\sigma_A$ would improve the
fit. Consequently, $-\ln\mathcal{L}_D\neq \chi^2/2$; every $\chi^2$ for the Balmer decrement is computed from the residuals.

In the baseline case, we sample 15 parameters, listed with
their priors in Table~\ref{tab:posterior}. The attenuation index $n_{\rm att}$ is held at
$1.177$, as described in \S\ref{sec:model_dec}.

\vspace*{-.4cm}
\subsection{Convergence and information content}
\label{sec:results_conv}
\vspace*{-.2cm}

We perform our MCMC analysis using \textsc{MontePython}~\cite{Brinckmann:2018cvx} with a
Metropolis\,-\,Hastings sampler.
Four chains were run to a total of $4.17\times10^5$ accepted samples after burn-in.
For the joint fit, the chains give a Gelman\,-\,Rubin statistic
$R-1<0.003$ on every parameter, the slowest direction being $\sigma_{M_{\rm UV}}$,
and a Kish effective sample size of $2.2\times10^{5}$ over the four chains.

At the best fit we obtain $\chi^2 = 124.6$ for $153$ degrees of freedom ($168$ data points and $15$ free parameters), $p = 0.96$,\footnote{$p$ is the probability that a $\chi^2$ distribution with that number of degrees of freedom exceeds the measured value.} i.e.,~a $\chi^2$ below its expected value, mostly because of the conservative errors we adopt (\S\ref{sec:data_all}).

\begin{table}[t]
\centering
\caption{Per-dataset $\chi^2$ of the joint fit, at the best fit; $n$ is the number of data points (LF bins, or galaxies for the Balmer decrement).  Starred rows do not enter the likelihood and are used for validation in Appendices~\ref{app:lensing} and~\ref{app:hst}.}
\label{tab:joint_chi2}
\begin{tabular}{lrrr}
\hline
Dataset & $n$ & $\chi^2$ & $\chi^2/n$ \\
\hline
HST UVLF $z=4$\,-\,$8$            & 51 &  38.7 & 0.76 \\
JWST UVLF $z=9$\,-\,$12.5$ & 28 & 18.3 & 0.65 \\
\Ha LF  & 21 & 13.2 & 0.63 \\
Balmer decrement          & 68 &  54.3 & 0.80 \\
\hline
Total                     & 168 & 124.6 & --- \\
\hline
\hline
HST $z=9^\ast$            &  5 & 7.2 & 1.4 \\
HST $z=10^\ast$           &  5 & 103.8 & 20.8 \\
Lensed HST UVLF $z=3.8^\ast$ & 9 & 6.6 & 0.7 \\
Lensed HST UVLF $z=4.9^\ast$ & 9 & 34.5 & 3.8 \\
Lensed JWST UVLF $z=7^\ast$        &  7 &  10.3 & 1.5 \\
\hline
\end{tabular}
\end{table}

Table~\ref{tab:joint_chi2} summarises the goodness of fit dataset by dataset, $n$ being the number of data points of each.
In the joint fit, the $79$ UVLF points give
$\chi^2 = 57.0$ for $72$ degrees of freedom ($7$ SFR parameters), $p = 0.90$.
As a further test, we compare our best fit with the lensed
datasets, which enter no likelihood and are thus pure predictions. Two of them are reproduced without
adjustment: Ref.~\cite{Bouwens:2022ojz} at $z_{\rm eff}=3.8$ gives
$\chi^2=6.6$ on $9$ points, and GLIMPSE gives
$10.3$ on $7$, a demanding comparison since its faintest bin lies $4.5$~magnitudes below the faintest fitted bin at $z=7$. The $z_{\rm eff}=4.9$ bins of Ref.~\cite{Bouwens:2022ojz}, instead, give $\chi^2=34.5$ on $9$ points.\footnote{While this work was being completed, Ref.~\cite{Kokorev2026} released a UVLF at $z\simeq8$\textcolor{red}{--}$11$ from Roman commissioning data, collected in two fields that do not overlap with those of our analysis. We verified that our model is consistent with these independent data by computing the $\chi^2$ of our best fit against the UVLF they measure, $\chi^2=22.7$ ($p=0.16$), most of it coming from the $8.5<z<9.5$ bin, where the Roman points lie below Ref.~\cite{Donnan2024}. We also estimate that including these data would shift our SFR parameters by $\lesssim1\sigma$. This early release shows the great potential of Roman.}

In the \Ha\ sector, the joint fit gives $\chi^2 = 67.5$ for $81$ degrees of freedom ($89$ points, $8$ line parameters),
$p = 0.86$. The Balmer decrement is fitted with $\chi^2/n = 0.80$
over all $68$ galaxies, so the model reproduces at the same time the near-Case-B
values of Ref.~\cite{Sandles2024} and the substantially attenuated ones of
Ref.~\cite{Tsujita2025}.

\vspace*{-.3cm}
\subsection{Results}
\label{sec:fit_results}
\vspace*{-.2cm}

Table~\ref{tab:posterior} reports the results for all 15 parameters of our
analysis. In addition to the usual credible intervals, we report the ratio of the posterior
standard deviation to that of the prior box, $\sigma_{\rm post}/\sigma_{\rm flat}$:\footnote{We use the standard deviation of a uniform distribution over the prior box, $\sigma_{\rm flat}=\Delta_{\rm prior}/\sqrt{12}$, $\Delta_{\rm prior}$ being the width of the box.} a value close to unity would indicate that the data provide little additional information along that direction compared to the prior. All parameters are well constrained except $\beta_\star$ and $\beta_1$, which are prior-dominated.

\begin{figure}[t]
    \centering
    \includegraphics[width=\linewidth]{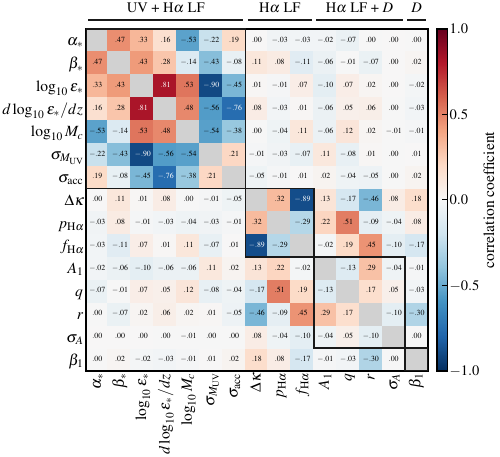}
    \caption{Correlation coefficients of the baseline
    joint fit. Parameters are grouped by the likelihoods they enter, labelled above the matrix: the SFR parameters enter both the UVLF
    and the \Ha LF, $\Delta\kappa$, $p_{\Ha}$ and $f_{\Ha}$ only the \Ha LF,
    the dust parameters $A_1$, $q$, $r$ and $\sigma_A$ both the \Ha LF and the
    Balmer decrement ($D$), and $\beta_1$ only the decrement. Off-diagonal blocks measure how strongly parameters constrained by
    different observables are degenerate with each other.}
    \label{fig:cov}
\end{figure}

\begin{figure}[t]
    \includegraphics[width=\linewidth]{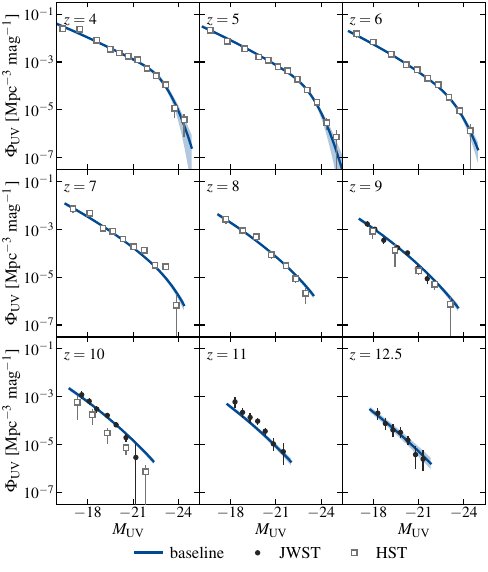}
    \caption{Rest-frame UVLF, blank field only. Open squares are the HST-era data of Ref.~\cite{Bouwens2021} and filled
    circles the JWST-era data of Ref.~\cite{Donnan2024}; where they
    overlap, we fit only the JWST data, and
    show the HST points for comparison. Magnitudes and number densities are corrected
    for dust and converted to our cosmology. The blue curve and band are the median of the
    baseline joint posterior and its $95\%$ credible interval. 
}
    \label{fig:uvlf}
\end{figure}

\begin{figure}[t]
    \includegraphics[width=\linewidth]{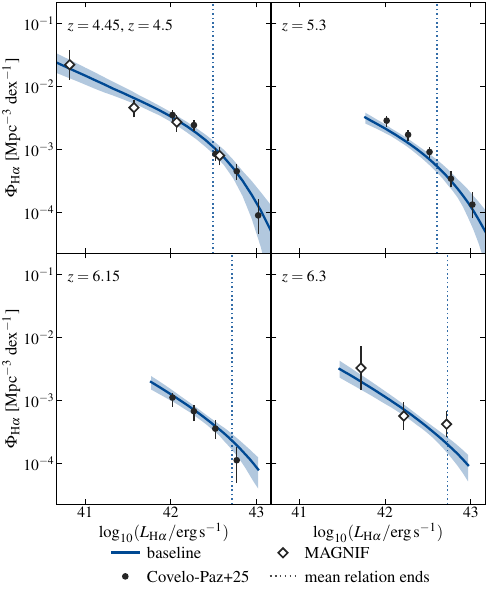}
    \caption{Observed JWST-era \Ha LF. Filled circles are
    the blank-field measurement of Ref.~\cite{CoveloPaz2025} and open diamonds the
    lensed sample of Ref.~\cite{Fu2025}; the two overlap at $z\simeq4.5$. Luminosities are not dust corrected: unlike the UVLF, our analysis
    forward-models the attenuation.
    The blue curve and band are the median of the baseline joint posterior and its
    $95\%$ credible interval. The dotted vertical line marks the maximum of the
    mean $L_{\Ha}({\rm SFR})$ relation: bins beyond it are
    populated only by upward scatter, and constrain
    $\sigma_{\Ha}$ and $f_{\Ha}$ of Eq.~\eqref{eq:sigline}. Its position, evaluated at the posterior median, depends on the prior-dominated $\beta_\star$.}
    \label{fig:half}
\end{figure}

\begin{figure}[t]
    \includegraphics[width=\linewidth]{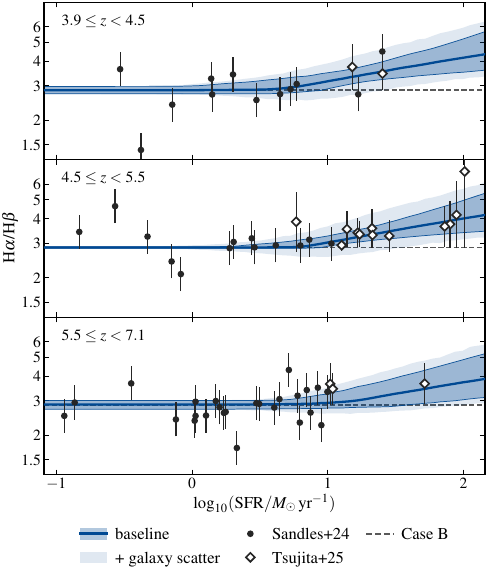}
   \caption{Balmer decrement against SFR.
    Filled circles are the galaxies of Ref.~\cite{Sandles2024}, open diamonds those of Ref.~\cite{Tsujita2025}. Error bars show the published measurement errors for Ref.~\cite{Tsujita2025}, and $20\%D$ for Ref.~\cite{Sandles2024}. The blue curve is the median of the baseline joint posterior, evaluated in each SFR bin at the median redshift of the galaxies it contains: it sits at Case~B (dashed) below the dust switch-on, and rises linearly in $\lsfr$ above it. The dark band is the $95\%$ credible interval of this median relation. The light band adds the scatter expected for individual galaxies (Eq.~\eqref{eq:sigdec}): the intrinsic scatter of the attenuation, and the uncertainty on each galaxy's SFR. A galaxy is consistent with the model when its error bar reaches the light band. Below the switch-on, the model predicts Case~B for every galaxy, with no intrinsic scatter, so the likelihood attributes the spread of the data to their measurement errors.}
    \label{fig:decrement}
\end{figure}

Throughout, we summarise each posterior by its median, which we prefer to the mean or to the best fit because several of our marginal posteriors are skewed or bounded: the mean would be pulled by the tails and the prior edges, while the best-fit sample would be noisy. 
Figure~\ref{fig:cov} completes this information with the correlation matrix of the
baseline joint fit, while Figs.~\ref{fig:uvlf}, \ref{fig:half}
and~\ref{fig:decrement} compare the joint fit with the data. The two-dimensional
posteriors are shown in Figs.~\ref{fig:joint_posterior} (Appendix~\ref{app:lensing}, where we also discuss the effect of including UV lensed data), and~\ref{fig:Ha_ellipses} (Appendix~\ref{app:halpha}, where we discuss further test on the \Ha\ sector). We summarize the main findings below.

\paragraph{Separability.}\label{sec:results_joint_sep}
The correlation matrix shows that the parameters setting the SFR, constrained
through the UVLF, are almost uncorrelated with those of the \Ha\ sector:
the cross-correlation coefficients are each less than $|\rho|=0.12$. To test whether the two
sectors are indeed independent, we ran two further MCMCs, fitting the UVLF alone first, 
and the \Ha\ sector alone with the SFR parameters of the latter fixed to the
UVLF-only result. Every median agrees with the joint one to within $0.1\sigma$, and every width to within a few per cent, with the exception of $f_{\Ha}$, whose width grows by
$12\%$ in the joint fit. This is expected, since $f_{\Ha}$ multiplies $\tilde\sigma_{M_{\rm UV}}$ in the
line scatter budget, Eq.~\eqref{eq:sigline}: marginalising over
$\sigma_{M_{\rm UV}}$ costs precision on $f_{\Ha}$.
We adopt the joint posterior as our fiducial result, since it retains the full covariance.

\begin{figure}[t]
    \centering
    \includegraphics[width=\linewidth]{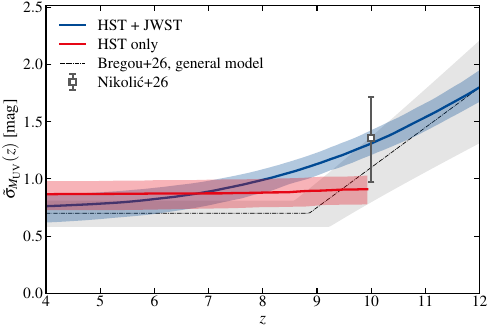}
    \caption{Posterior median and $68\%$ band of the scatter $\tilde\sigma_{M_{\rm UV}}(z)$ of Eq.~\eqref{eq:sigacc} from the UVLF fit in our baseline (blue) and using HST data alone (red, see Appendix~\ref{app:hst}). The grey dashed line shows the scatter of the most general model of Ref.~\cite{Bregou:2026}, which is the closest to ours: its free parameters are the efficiency and its redshift evolution, the scatter and its dependence on redshift and halo mass, the floor of the scatter, and the dust parameters. We plot it for the median parameters of their Table~B1, at their pivot mass $M_h=10^{11}\,M_\odot$. The grey band shows their $1\sigma$ errors: that of the floor where the scatter is constant and, where it rises, those of the normalisation and of the redshift slope added in quadrature without correlations (their real error may therefore be smaller). The square is the scatter at fixed halo mass, $M_h=10^{10.8}\,M_\odot$, that Ref.~\cite{Nikolic2026} quote at $z=10$ ($68\%$ interval), from a model with redshift-independent scatters fitted to UVLFs at $z\simeq8$\,-\,$12$ and to galaxy clustering at $z\simeq6$\,-\,$10.5$.}
    \label{fig:scatter_z}
\end{figure}

\paragraph{UVLF scatter.}\label{sec:result_scatter}
Our constraints on the SFR model can be read as a JWST-era extension of the
\textsc{gallumi} analysis, and are overall in agreement with the results of
Ref.~\cite{Bregou:2026}. Although the two analyses model the accretion rate and the
redshift dependence of the $M_{\rm UV}$ scatter differently, they reach the same
conclusion: the JWST data require the scatter in $M_{\rm UV}$ to grow with redshift,
without which the $z=11$ and $z=12.5$ UVLF bins cannot be fitted (see also Appendix~\ref{app:hst}). As
Fig.~\ref{fig:scatter_z} shows, the HST data alone do not require this growth. We verified that the growth required by the JWST data persists if the dust correction is changed, so it is not an artefact of our modelling. It is, however, partly degenerate with the evolution of the star formation efficiency: ${\rm d}\log_{10}\epsilon_\star/{\rm d}z$ is anticorrelated with $\sigma_{M_{\rm UV}}$ ($\sigma_{\rm acc}$), with $\rho=-0.56$ ($-0.76$).

Figure~\ref{fig:scatter_z} also shows the scatter of the most general model tested in
Ref.~\cite{Bregou:2026}, in which the free parameters include the efficiency and its redshift evolution, the scatter and its dependence on redshift and halo mass, the the floor of the scatter, and the dust parameters; this makes it the closest to ours among the models they test. The two give comparable results, although they parametrize the scatter differently from us: at their pivot halo mass, $\sigma_{\rm UV}(z)=\max[\sigma_{\rm min},\,\sigma_{{\rm UV},0}+(z-8)\,{\rm d}\sigma_{\rm UV}/{\rm d}z]$. The agreement is weaker for their minimal model, in which only the scatter evolves with redshift and $\sigma_{\rm min}=0.3$~mag is fixed: there the scatter grows at a rate comparable to ours at $z\gtrsim10$, but is lower than ours at all redshifts.

Finally, Figure~\ref{fig:scatter_z} can also be used to compare the range over which the total scatter $\tilde\sigma_{M_{\rm UV}}$ varies with the results of Ref.~\cite{Nikolic2026}. At $z\simeq10$, our results agrees with the scatter at fixed halo mass they infer, $1.36^{+0.36}_{-0.39}$~mag against our $1.32$. They describe this scatter as the sum of those around the stellar-to-halo mass relation (SHMR) and the star-forming main sequence (SFMS), of which our $\tilde\sigma_{M_{\rm UV}}$ is an effective combination. Although they claim to find no redshift evolution, this does not contradict our result: their scatters are $z$-independent by construction, and they fit only the faint end ($M_{\rm UV}>-20$) of the UVLFs of Ref.~\cite{Willott2024} at $z=8$\,-\,$12$. When fitted to the UVLFs of Ref.~\cite{Donnan2024}, as ours is, their model falls below the faint-end points at $z=\{11,12.5\}$, i.e.,~the bins requiring the growing scatter in our fit. Their broader uncertainty reflects using many scatter components, constrained by a single faint-end dataset over a narrower redshift range.

\paragraph{UVLF high-mass slope.}\label{sec:result_beta}
Another notable finding from our UVLF is that the high-mass slope is bounded only from above,
$\beta_\star<-0.9$ at $95\%$ confidence. This parameter describes galaxies in halos with
$M_h>M_c\simeq10^{11.9}\,M_\odot$, which are rare at the redshifts and volumes probed by current data. In their most general model, Ref.~\cite{Bregou:2026} also constrain $\beta_\star$ only weakly; in their minimal model the slope is instead measured, $\beta_\star=-0.86^{+0.26}_{-0.21}$, at the edge of our limit. The difference is consistent with the different scatter of the two analyses: with a small scatter, as in their minimal model, the bright end of the UVLF is produced by massive halos on the mean relation, whose shape fixes the slope, while with our larger scatter it is dominated by galaxies in lower-mass halos scattered upward, which carry little information on $\beta_\star$. Consistently, in their most general model the scatter is close to ours (Fig.~\ref{fig:scatter_z}) and the slope is less constrained.

\paragraph{H$\alpha$ luminosity.}\label{sec:Hadeficit}
We find an indication of a superlinear relation between SFR and $L_{\Ha}$ through the parameter
$p_{\Ha}=1.193^{+0.088}_{-0.082}$; a fit with $p_{\Ha}=1$ is disfavoured (Appendix~\ref{app:halpha}). This preference relies in part on the lensed \Ha LF of Ref.~\cite{Fu2025}: without it,
the median slope still excludes unity, but with less significance (Appendix~\ref{app:halpha_lensed}).
The average \Ha\ luminosity of our model, which is what the Kennicutt relation~\cite{Kennicutt1998} calibrates, is $\sim0.2$~dex below it at $\lsfr=0$, matches it at $\lsfr\simeq1$, and rises to $\sim0.2$~dex above it at $\lsfr=2$. On the other hand, the median galaxy in our model lies below this average at every SFR, because its $L_{\Ha}$ scatters more than its SFR (\S\ref{sec:model_half}): this is why $\Delta\kappa$, which sets the median through Eq.~\eqref{eq:lha}, prefers negative values while the average luminosity follows Ref.~\cite{Kennicutt1998} at the pivot.

 Since the SFR is the one
the UVLF assigns to each halo, the $p_{\Ha}$ tilt also implies that the \Ha-to-UV ratio grows with
SFR. Anything that lowers the \Ha\ per unit of {\it UV-inferred SFR}
preferentially in low-SFR galaxies could explain this result: burstier star formation at low
mass, which makes low-SFR galaxies more likely to be observed in the UV after a burst, when
\Ha\ has already faded; a higher escape fraction of ionizing photons, which thus do not recombine inside the galaxy and do not produce \Ha; or, on the other hand,
an ionizing-photon production efficiency $\xi_{\rm ion}$ that increases with SFR and raises the overall number of recombinations. The last two could arise from galaxies with higher SFR having also a more top-heavy IMF, or a harder ionizing spectrum.
Finally, collisional excitation of hydrogen could add H$\alpha$ beyond recombination.
This would also raise the intrinsic Balmer decrement, which our model however holds at the Case~B
value at $z_{\rm piv}$ (Eq.~\eqref{eq:dec}): the decrement data cannot isolate this effect, which would be absorbed into the attenuation.

\paragraph{H$\alpha$ dust attenuation.}
The data require the \Ha\ attenuation to grow with SFR with slope $q=0.724^{+0.269}_{-0.250}$~mag\,dex$^{-1}$; this is steeper than what one obtains by rescaling the UV dust prescription to the \Ha\ line, as described in Appendix~\ref{app:halpha}. 
As for its amplitude, the \Ha\ attenuation at the pivot is consistent with zero, while it is consistent with the median attenuation of Ref.~\cite{CoveloPaz2025} at the corresponding SFR. The dust scatter $\sigma_A$ is consistent with zero and contributes little to the total line scatter $\sigma_{\Ha}$ (Eq.~\eqref{eq:sigline}). The line
scatter is therefore set by $f_{\Ha}$, $p_{\rm eff}$ and $\tilde\sigma_{M_{\rm UV}}(z)$, with the dust entering only through the slope $q$ in $p_{\rm eff}$. 

\paragraph{Intrinsic Balmer decrement.}
The parameter $\beta_1$,
which sets the $z$-evolution of the intrinsic Balmer decrement, is poorly constrained. We find
$\beta_1=0.013^{+0.089}_{-0.091}$, consistent with no evolution away from Case~B, but only $26\%$ narrower than its prior. Improving the constraints on this parameter would require constraining \Hb\ through other observables, for example its ratio to metal lines. We extend this analysis in our follow-up paper~\cite{Libanore:2027}.

\vspace*{-.4cm}
\subsection{Implications for high-$z$ galaxies}
\vspace*{-.2cm}

Having access to both the UV and \Ha\ emissions makes it possible to investigate the properties of high-$z$ galaxies. We summarize the take-home messages from our analysis. 

\vspace*{-.4cm}
\subsubsection{Star-formation efficiency}
\vspace*{-.2cm}

\begin{figure}[t]
    \centering
    \includegraphics[width=\linewidth]{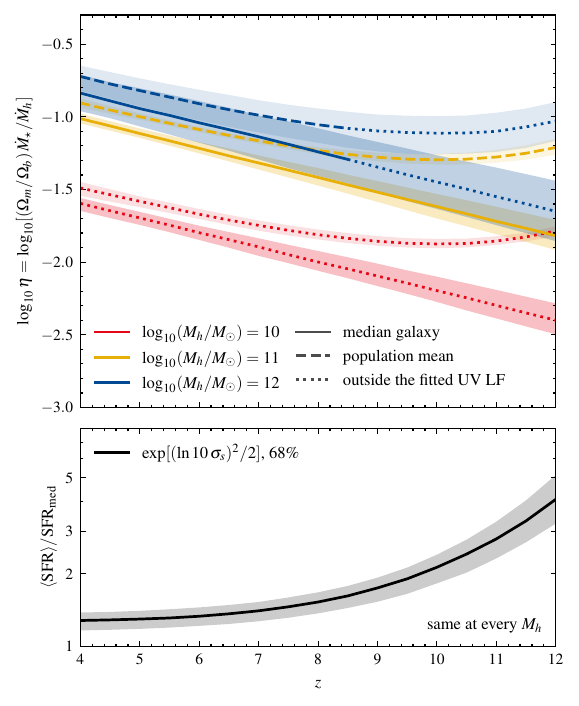}
    \caption{Star-formation efficiency of our joint baseline model. \emph{Top:} $\eta$ (Eq.~\eqref{eq:sfe}) at three $M_h$, for the median galaxy (solid) and the mean over the log-normal SFR distribution (dashed); bands are the $68\%$ credible intervals over the posterior. The mean sets the UV luminosity density, directly measured by data, so it is more tightly constrained. The median, instead, trades off against the scatter (a larger scatter can be offset by a lower median), and inherits its uncertainty. Lines turn dotted where the median galaxy of that halo mass is brighter or fainter than every bin of the fitted UVLF at that redshift, i.e.,~where $\eta$ is extrapolated. \emph{Bottom:} ratio of the mean to the median SFR at fixed halo mass, $\exp[(\ln10\,\sigma_s)^2/2]$, the same at every $M_h$ (median and $68\%$ interval over the posterior). As the scatter grows with redshift, the mean efficiency evolves much less than the median: between $z=5$ and $12.5$ the median declines by $\simeq0.74$~dex, the mean by $\simeq0.15$~dex.}
    \label{fig:sfe}
\end{figure}

We can constrain the efficiency with which halos convert baryons into stars,
\begin{equation}\label{eq:sfe}
    \eta(M_h,z)\equiv \frac{\Omega_m}{\Omega_b}\frac{\dot M_\star}{\dot M_h}=\frac{\Omega_m}{\Omega_b}\,f_{\rm duty}f_\star ,
\end{equation}
with $f_{\rm duty}$ and $f_\star$ from Eqs.~\eqref{eq:fduty} and~\eqref{eq:fstar}; at $M_h=M_c$, $\eta$ equals $\epsilon_\star(z)$ of Eq.~\eqref{eq:eps}, up to the duty cycle. Figure~\ref{fig:sfe} shows the efficiency of the median galaxy and the population mean at fixed halo mass. The two differ because the SFR at fixed $M_h$ is log-normal: the mean exceeds the median by $\exp[(\ln10\,\sigma_s)^2/2]$, with $\sigma_s=\tilde\sigma_{M_{\rm UV}}/2.5$. The median efficiency peaks close to $M_c\simeq10^{11.9}\,M_\odot$ and, at fixed halo mass above the atomic-cooling scale, declines by $\simeq0.74$~dex between $z=5$ and $12.5$. Over the same interval the growing scatter raises the mean-to-median ratio by $\simeq0.59$~dex, so the mean efficiency changes by only $\simeq0.15$~dex. In our fit, the excess of bright galaxies at $z\gtrsim10$ is therefore accommodated by a broader distribution of SFRs around an almost non-evolving mean, rather than by a more efficient median galaxy. This is also the direction of the degeneracy between ${\rm d}\log_{10}\epsilon_\star/{\rm d}z$ and $\sigma_{\rm acc}$ ($\rho=-0.76$): the UVLFs constrain the mean efficiency better than its split into a median and a scatter.

Our picture is consistent with the conclusions of Ref.~\cite{Nikolic2026}, who find no evidence for a redshift evolution of the stellar-to-halo mass relation (SHMR): in both analyses the mean conversion of halo growth into stars hardly evolves, and the UVLFs are reproduced largely through the scatter. As discussed in \S\ref{sec:result_scatter}, the two differ in how the scatter is distributed: theirs is redshift-independent by construction and grows toward low stellar masses, ours is mass-independent and grows with redshift. In both analyses, the normalisation of the efficiency is degenerate with the scatter in the UVLFs alone. Ref.~\cite{Nikolic2026} partly break this degeneracy by including clustering data, which disfavours a large scatter around the SHMR; such measurements would also be the natural way to break the degeneracy between ${\rm d}\log_{10}\epsilon_\star/{\rm d}z$ and $\sigma_{\rm acc}$ in our model.

\vspace*{-.4cm}
\subsubsection{Star-formation rate density}
\vspace*{-.2cm}

\begin{figure}[t]
    \centering
    \includegraphics[width=\linewidth]{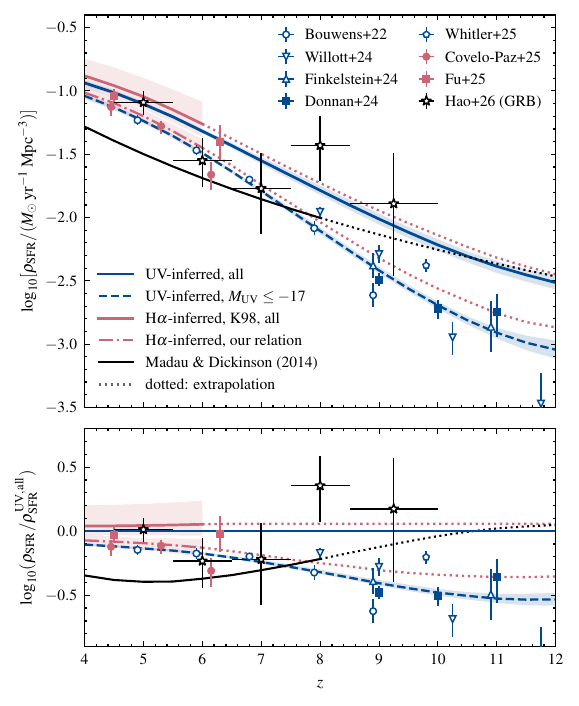}
    \caption{Cosmic SFRD. {\it Top:} lines are posterior medians of the population-mean SFRD, bands their 68\% credible intervals. Blue: UV-inferred, i.e.,~the SFRD of the model, for all galaxies (solid) and only for those with $M^{\rm obs}_{\rm UV}\leq-17$ (dashed). Red: H$\alpha$-inferred from the dust-corrected H$\alpha$, with the calibration of Ref.~\cite{Kennicutt1998} (K98, dot-dashed) or by inverting our median relation (solid). Black: the fit of Ref.~\cite{MadauDickinson2014}, in its own $\kappa_{\rm UV}$ convention, for reference. Dotted lines are extrapolations: the H$\alpha$ curves beyond the last redshift of the \Ha LF, the fit of Ref.~\cite{MadauDickinson2014} beyond that of its data. Points: UV SFRDs to $M_{\rm UV}=-17$ from HST~\cite{Bouwens:2022ojz} and JWST~\cite{Willott2024,Finkelstein2024,Donnan2024,Whitler2025}, corrected for dust with the $A_{\rm UV}$ of our model; dust-corrected H$\alpha$ SFRDs~\cite{CoveloPaz2025,Fu2025}, rescaled to K98; SFRDs from GRBs~\cite{Hao2026} (stars). Filled symbols are from samples whose LFs enter our likelihood. {\it Bottom:} curves and points divided by the UV-inferred SFRD of all galaxies. \vspace*{-.3cm} }
    \label{fig:sfrd}
\end{figure}

Integrating over the halo population gives the cosmic star-formation rate density (SFRD), shown in Fig.~\ref{fig:sfrd}. The SFRD is the total SFR per unit volume, so in each halo it is set by the mean SFR of its galaxies:
\begin{equation}
  \rho_{\rm SFR}(z)=\frac{\Omega_b}{\Omega_m}\,e^{[\ln10\,\sigma_s(z)]^2/2}\int{\rm d}M_h\,\frac{{\rm d}n}{{\rm d}M_h}\,\dot M_h\,\eta(M_h,z),
  \label{eq:sfrd}
\end{equation}
where $\eta$ is the median efficiency and the exponential converts it into the mean. This is a population mean for one set of model parameters. We evaluate it for a set of posterior draws: the curves in Fig.~\ref{fig:sfrd} show the median of these values and the bands give their 68\% credible interval, which reflects our uncertainty on the parameters. The integral runs over the whole halo grid, $10^{7}\leq M_h/M_\odot\leq10^{14}$.

In our model the UV luminosity is $L_{\rm UV}={\rm SFR}/\kappa_{\rm UV}$, so the {\it UV-inferred SFRD}, $\kappa_{\rm UV}\rho^{\rm int}_{\rm UV}$, follows Eq.~\eqref{eq:sfrd}.
The dashed line stops at the integration limit of the data we compare with, $M^{\rm obs}_{\rm UV}\leq-17$, which lowers the SFRD: fainter galaxies carry a growing share of the SFRD at higher redshift. The cut applies to the observed magnitude of each galaxy, which the model obtains from its SFR through the dust law of Eq.~\eqref{eq:auv}. The cut is close to the limit of the fit of Ref.~\cite{MadauDickinson2014}, which is based on dust-corrected UV and IR data. We show it in its own convention, $\kappa_{\rm UV}=1.15\times10^{-28}\,\Msun\,{\rm yr^{-1}}/({\rm erg\,s^{-1}Hz^{-1}})$, which lies $0.06$~dex below ours. Our SFRD is $\sim 0.2$~dex above their fit at $z=4$\,-\,$6$, $0.06$~dex of which comes from the different $\kappa_{\rm UV}$, and crosses it at $z\simeq7.4$.

The {\it H$\alpha$-inferred SFRD}, instead, depends on how $L_{\Ha}$ is converted into SFR. We show two conversions: the first is the calibration of Ref.~\cite{Kennicutt1998} applied to the dust-corrected H$\alpha$, $\rho^{\rm int}_{\Ha}/\kappa_{\Ha}$, which is what an observer would typically infer. It shows the effect of the $p_{\Ha}$ tilt of the average relation of \S\ref{sec:Hadeficit} at the population level: most of the SFRD comes from galaxies with low SFR, where the average H$\alpha$ luminosity lies below the Kennicutt relation, so this conversion only recovers 85\% (74\%) of the SFRD at $z=4$ ($z=6$). The second relation inverts our median relation galaxy by galaxy. This returns the median SFR, but stretches the fluctuation of each galaxy about it by $f_{\Ha}$, so the inferred SFRD exceeds the UV one by $\exp[(\ln10\,\sigma_s)^2(f_{\Ha}^2-1)/2]\sim 0.05$~dex at $z=4$\,-\,$6$. This represents not a different star-formation history, but the bias of applying a median relation to individual galaxies. Above $z=6.3$, the centre of the last redshift bin of the \Ha LF, both H$\alpha$ curves are extrapolations.

Finally, the points we show in Fig.~\ref{fig:sfrd} are measurements from different observables. The UV SFRDs integrate the UVLF to $M_{\rm UV}=-17$, from HST at $z\simeq5$-$9$~\cite{Bouwens:2022ojz} and from JWST at $z\geq8$~\cite{Willott2024,Finkelstein2024,Donnan2024,Whitler2025}, all converted to our $\kappa_{\rm UV}$ and dust-corrected using the $A_{\rm UV}$ of our model. Only Ref.~\cite{Donnan2024} enters our likelihood; Ref.~\cite{Bouwens:2022ojz} does not, but it adopts the characteristic magnitudes of Ref.~\cite{Bouwens2021}, which we fit, so neither is an independent test. At $z\simeq5$\,-\,$8$ the HST points lie on the dashed blue line describing our model for the same integration limit; at $z\geq8$ the determinations scatter about it from $-0.45$~dex (Ref.~\cite{Willott2024}, $z=11.75$) to $+0.26$~dex (Ref.~\cite{Whitler2025}, $z=9.8$), i.e.,~by up to $4\sigma$ of their quoted errors. This is a known tension among the high-$z$ UVLFs, which differ in field, area and faint-end slope. 

The H$\alpha$ SFRDs of Refs.~\cite{CoveloPaz2025,Fu2025} are dust-corrected by the authors and use calibrations different from ours; we rescale them to Ref.~\cite{Kennicutt1998}. Both samples enter our likelihood, but through their observed \Ha LFs, not through these SFRDs. Despite the different dust corrections, all points agree within $1.6\sigma$ with our Kennicutt SFRD integrated down to their luminosity limit.

Finally, the black points in the figure are inferred from long duration gamma-ray bursts (GRBs), which trace the formation of massive stars independently of the luminosity of their host. Thus, their rate measures the total SFRD, without a luminosity limit, and should be compared with the SFRD integrated over all galaxies in our model, i.e.,~the solid blue line. Ref.~\cite{Hao2026} assumes that the rate of long GRBs is proportional to the SFRD at $z\gtrsim3$, and derive the SFRD in five bins at $4.5\leq z\leq10$ from the Swift long GRBs with measured redshifts, normalising the rate to the average observed SFRD at $z\sim4$, which they set to $\log_{10}[\rho_{\rm SFR}/(M_\odot\,{\rm yr^{-1}\,Mpc^{-3}})]=-1.10$. The GRBs therefore fix only the evolution of the SFRD: their normalisation lies 0.16~dex below our SFRD at $z=4$, and their errors are Poisson only. Within these limits, the GRB SFRD agrees with our model to within $1.3\sigma$ in every bin. At $z\geq8$ the GRB points lie above the UV data integrated to $M_{\rm UV}=-17$, as did earlier GRB estimates~\cite{Kistler2009}: like our model, they require a substantial contribution from galaxies fainter than reached by the UV surveys, which is also the conclusion of Ref.~\cite{Hao2026}.

\vspace*{-.4cm}
\subsubsection{Burstiness}
\vspace*{-.2cm}

\Ha\ and UV emission trace the SFR on different timescales: \Ha\ requires the ionizing photons of massive, short-lived stars and responds to the last $\sim10$~Myr, while the UV continuum, to which less massive stars also contribute, averages over $\sim100$~Myr. Four of our parameters describe how the two tracers relate at the population level: $\Delta\kappa$ and $p_{\Ha}$ set their median relation, $f_{\Ha}$ the H$\alpha$ scatter relative to the UV one, and $\sigma_{\rm acc}$ the growth of their shared scatter with redshift. 

If star formation is bursty, H$\alpha$, with its shorter timescale, should vary more than the UV. In our model, the H$\alpha$ scatter at fixed halo mass is $\propto f_{\Ha}\,p_{\Ha}\,\tilde\sigma_{M_{\rm UV}}$ (Eq.~\eqref{eq:sigline}): for $f_{\Ha}=1$, the line scatter corresponds to the UV scatter propagated through the median relation, while $f_{\Ha}>1$ would point to an \Ha-specific variability. We find $f_{\Ha}=1.18^{+0.48}_{-0.40}$, consistent with unity: although H$\alpha$ scatters about $40\%$ more than the UV ($f_{\Ha}p_{\Ha}\simeq1.4$), the data do not require any extra short-timescale variability, since part of this excess comes from the steep median relation. 

However, this does not exclude bursty star formation, for two reasons. First, our model describes the variability of star formation through a single fluctuation per galaxy, drawn at fixed halo mass and applied to both tracers: a burst moves H$\alpha$ and UV together, so comparing the two carries no information on it beyond $f_{\Ha}$. In real galaxies, instead, a burst raises both tracers, but H$\alpha$ fades faster than UV, so the two are only partially correlated. In our model, instead, $f_{\Ha}$ can only rescale the H$\alpha$ response, not decorrelate it from the UV. This simplification does not bias our fit: each LF depends only on the distribution of its own tracer and is insensitive to the correlation, which matters only for quantities that combine both luminosities galaxy by galaxy, such as the published distributions of H$\alpha$-to-UV ratios~\cite{Simmonds2024b,Endsley2025} used by Ref.~\cite{Munoz:2026gxp}. We do not include them, because those samples partly overlap with the galaxies of the LFs we fit.

Second, $f_{\Ha}$ is anticorrelated with $p_{\Ha}$ ($\rho=-0.29$): the bright end of the \Ha LF can be reached either with a larger scatter or with a steeper median relation, so a burstier H$\alpha$ could coexist with a more linear relation. Re-running the analysis with $p_{\Ha}=1$, we find that $f_{\Ha}$ rises, but the data disfavour this solution (Appendix~\ref{app:halpha}): trading the superlinear relation for a larger H$\alpha$-specific scatter is disfavoured, not excluded.

Finally, our H$\alpha$ scatter depends on the SFR only through dust. Intrinsically, it is the same at every halo mass, unlike models in which burstiness grows toward low $M_h$~\cite{Munoz:2026gxp,Nikolic2026}; above the dust switch-on, the attenuation rising with SFR compresses the observed H$\alpha$, lowering the local slope from $p_{\Ha}=1.19$ to $p_{\Ha}-0.4q\simeq0.90$, so the observed H$\alpha$ scatter of dusty galaxies is about $25\%$ smaller, while the scatter of the attenuation itself ($\sigma_A<0.35$~mag) adds little. 

Beyond the scatter, the two parameters of the median relation, Eq.~\eqref{eq:lha}, fix how much H$\alpha$ the median galaxy emits for its UV. We express this through ${\rm SFR}_{\Ha}/{\rm SFR}_{\rm UV}$, the ratio of the SFRs inferred from the two tracers with the calibrations of Ref.~\cite{Kennicutt1998}:
\begin{equation}
  \log_{10}\frac{{\rm SFR}_{\Ha}}{{\rm SFR}_{\rm UV}} = \Delta\kappa - 0.03 + (p_{\Ha}-1)(s-s_p),
\end{equation}
where $0.03$~dex is the difference between our $\kappa_{\rm UV}$ and that of Ref.~\cite{Kennicutt1998}. At the pivot, $s_p=1$, the median galaxy has ${\rm SFR}_{\Ha}/{\rm SFR}_{\rm UV}\simeq0.73$, i.e.,~about three quarters of the H$\alpha$ its UV would imply, and the ratio grows as ${\rm SFR}^{\,p_{\Ha}-1}$. A median ratio below unity is often read as a signature of bursty star formation, with most galaxies observed after a burst, once their H$\alpha$ has faded~\cite{Weisz2012,Emami2019,Austin:2025hxd}. In our model it reflects the larger scatter of H$\alpha$, since the average galaxy follows the Kennicutt relation at the pivot (\S\ref{sec:Hadeficit}); bursty star formation is one way, but not the only one, to produce this scatter (\S\ref{sec:fit_results}), and our model cannot separate them.

\vspace*{-.4cm}
\subsubsection{Ionizing photon budget}  
\vspace*{-.2cm}

\Ha\ photons are produced in the recombination cascade that follows
photoionization inside each galaxy, and comparing them with the UV continuum yields the ionizing
photon production efficiency, $\xi_{\rm ion}$, times the fraction
$(1-f_{\rm esc})$ of ionizing photons that do not escape into the IGM. Our analysis constrains this quantity integrated over the galaxy population; we discuss this result and its implications for the EoR in the companion paper~\cite{Libanore:companion}.


\vspace*{-.4cm}
\section{Looking ahead}
\label{sec:ahead}
\vspace*{-.2cm}

Our HST+JWST analysis is limited by the small areas of these surveys, which contain few of the rare bright galaxies, and by their flux limits, which leave the faint ones unobserved. Roman and SPHEREx will soon address both limitations, observing the same galaxy population that \JWST\ has probed, but measuring different properties: Roman will count galaxies in the rest-frame UV over areas no current facility can reach~{\cite{STScI_HLWAS,Zasowski:2025gki}}, while SPHEREx will make LIM measurements at relevant redshifts~\cite{SPHEREx:2014bgr,Bock:2025ijl}, and determine the aggregate H$\alpha$ emission of the whole population without resolving individual galaxies.

In this section, we use a Fisher forecast to quantify how Roman and SPHEREx will improve the constraints on our model. Because our model describes both the UV and H$\alpha$ observables jointly, we can add each experiment to the same HST+JWST posterior, with its full covariance. Roman and SPHEREx observables probe redshifts within the range of the HST and JWST data we analysed in the previous sections; therefore, the analysis that follows requires no extrapolation in redshift.

\vspace*{-.4cm}
\subsection{Roman}
\label{sec:forecast_roman}
\vspace*{-.2cm}

The Roman grism covers $1.00$\,-\,$1.93$~\micron\ and the prism
$0.75$\,-\,$1.80$~\micron~\cite{STScI_HLWAS}.
H$\alpha$ leaves this window above $z\simeq1.9$, so Roman cannot observe it at the redshifts we consider. 
Instead, Roman will measure the rest-frame UVLF, and hence
constrain only the seven parameters of the SFR backbone. To combine it with the full JWST posterior, we extend the Fisher matrix to $15\times15$ by adding zeros for the remaining eight H$\alpha$-sector parameters.

\begin{figure*}[ht!]
\centering
\includegraphics[width=\textwidth]{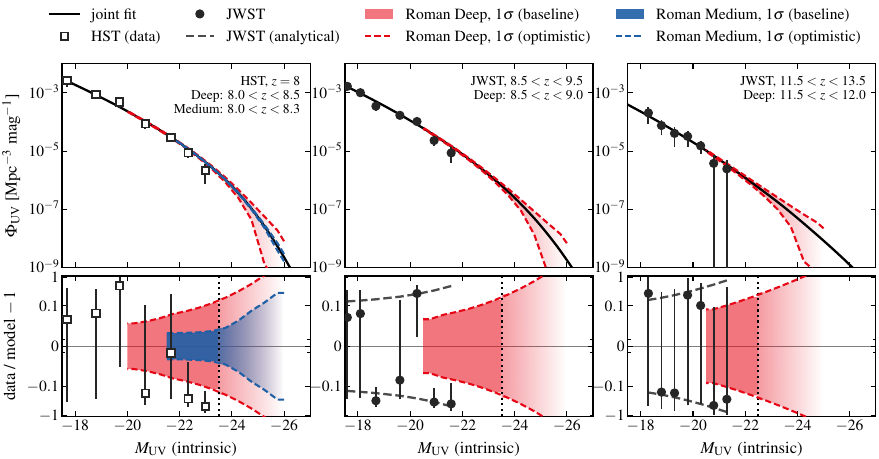}
\caption{{\it Top:} the UVLF of our joint fit and the published HST (open squares) and JWST (filled circles) measurements, as in Fig.~\ref{fig:uvlf}, with the $1\sigma$ errors of Eq.~\eqref{eq:roman_frac} that the Roman Deep and Medium tiers would reach in the nearest Roman shell, given in each panel. Filled, darker bands correspond to the baseline bright edge ($M^{\rm obs}_{\rm UV}=-22$, black dotted line on the intrinsic scale), dashed outlines to the optimistic one ($M^{\rm obs}_{\rm UV}=-24$). Brightward of the dotted line, the fading fill marks the intermediate cases between the two. On this logarithmic scale errors of a few per cent are thinner than the model curve, and errors above $95\%$ are clipped at the lower edge. {\it Bottom:} residuals of the data with respect to the median, on a symmetric logarithmic scale linear within $\pm0.05$, with the same Roman errors around zero; the black dashed lines show the error that Eq.~\eqref{eq:roman_cov} expects for JWST. Where they overlap in magnitude, Roman Deep reaches $6\times$\,-\,$11\times$ the precision of the current data. Medium appears only in the $z=8$ panel, but there it reaches $22\times$ the precision of the HST data, with errors of $2.1$\,-\,$2.4\%$ set by the systematic floor. }
\label{fig:roman_uvlf_errors}
\end{figure*}

We run the forecast for the Medium and Deep tiers of the Roman High-Latitude Wide-Area Survey (HLWAS, Table~\ref{tab:roman_tiers}). For the UVLF we consider Roman imaging alone, with galaxies selected through the Lyman-break technique: since neutral hydrogen in the IGM absorbs light blueward of the Ly$\alpha$ line in the galaxy spectrum, a galaxy at $z$ disappears from the filters below $1216\,(1+z)$~\AA\ and remains visible in the redder ones. We count a galaxy as selected when it drops out of one filter and is detected in two filters redward of the break, a minimal version of the standard dropout selections~\cite{Bouwens:2014fua}. The Medium tier has three filters, F106, F129 and F158: a galaxy drops out of the bluest one, centred at $1.06$~\micron, at $z\gtrsim7.7$, and out of the second above $z\simeq8.3$. Medium can therefore select galaxies only over $7.7<z<8.3$. The Deep tier adds the bluer F087 and the redder F146, F184 and F213, which allow it to select galaxies over $6.2<z<12.8$. This choice is conservative for both tiers: combining them with bluer imaging from other instruments, e.g.,~the Vera Rubin Observatory~\cite{LSST:2008ijt}, would allow us to identify the break at lower $z$.

We analyse the two tiers separately and never combine them, since the two Deep fields lie inside the Medium footprint~\cite{STScI_HLWAS,Zasowski:2025gki}. To set the depth of each tier and its faint magnitude limit, at each redshift we use the $5\sigma$ depth of the filter, among those redward of the Lyman break, that observes rest-frame $1500$~\AA\ most closely.\footnote{We conventionally define $M_{\rm UV}$ in the UVLF with respect to rest-frame $1500$~\AA; a filter observing a different wavelength would require a UV-colour correction, which is uncertain.} The limiting magnitudes are dereddened with the same $A_{\rm UV}(z,M_{\rm UV})$ relation, Eq.~\eqref{eq:auv}, used for the JWST data, so that the forecast and the calibration are consistent; they range from $M_{\rm UV}^{\rm lim}=-19.6$ to $-20.7$ for Deep and are $\simeq-21.6$ for Medium. At the bright end, instead, we consider two limits, both set on the observed magnitude and dereddened in the same way. In our baseline we stop at $M^{\rm obs}_{\rm UV}=-22$, faintward of which the UVLF at $z\sim4$\,-\,$7$ is dominated by star-forming galaxies~\cite{Harikane2022}. In an optimistic case we extend the bins to $M^{\rm obs}_{\rm UV}=-24$, brightward of which AGN dominate~\cite{Harikane2022}. This limit is optimistic for two reasons. First, it assumes that AGN can be removed from the samples, so that the data can be described by our galaxy-only model. Second, once corrected by dust, the brightest bins reach intrinsic magnitudes as bright as $M_{\rm UV}\simeq-26$, well beyond the brightest bins of our fit. 
Between the faint and bright limits we use bins $0.5$~mag wide on a fixed grid, so that the faint edge of the last bin is the $5\sigma$ limit rounded to the nearest bin edge. Our redshift shells, $\Delta z=0.5$ wide, are clipped to the range each tier selects: Deep has twelve shells over $6.2<z<12$, Medium two over $7.7<z<8.3$. Deep selects galaxies up to $z=12.8$, but above $z=12$ the only band redward of the break is F213, too shallow to detect galaxies according to our model, so we stop there.

\begin{table*}[t]
\centering
\caption{The tiers of the Roman High-Latitude Wide-Area Survey (HLWAS) we consider~\cite{STScI_HLWAS,Zasowski:2025gki}, with their $5\sigma$ point-source depths (AB) in their filters. The last columns give the approximate number of galaxies, $N_{\rm gal}$, that our model predicts between the baseline bright edge and the $5\sigma$ limit, in each redshift shell $[z,z+0.5]$ used in our analysis (see text for details).}
\label{tab:roman_tiers}
\setlength{\tabcolsep}{4.3pt}
\begin{tabular}{lcc|cccccccccccc}
\hline
Tier & Area & Depth & \multicolumn{12}{c}{$N_{\rm gal}$ in the shell $[z,z+0.5]$} \\
\cline{4-15}
 & [deg$^2$] & [AB] & $6$ & $6.5$ & $7$ & $7.5$ & $8$ & $8.5$ & $9$ & $9.5$ & $10$ & $10.5$ & $11$ & $11.5$ \\
\hline
Medium & 2415 & $26.4$\,-\,$26.5$ &  &  &  & $\!10^{5}$ & $\!10^{5}$ &  &  &  &  &  &  &  \\
Deep   & 19.2 & $25.9$\,-\,$28.3$ & $\!7\!\times\!10^{4}$ & $\!5\!\times\!10^{4}$ & $\!3\!\times\!10^{4}$ & $\!2\!\times\!10^{4}$ & $\!10^{4}$ & $\!4\!\times\!10^{3}$ & $\!3\!\times\!10^{3}$ & $\!2\!\times\!10^{3}$ & $\!2\!\times\!10^{3}$ & $\!5\!\times\!10^{2}$ & $\!4\!\times\!10^{2}$ & $\!3\!\times\!10^{2}$ \\
\hline
\end{tabular}
\end{table*}

Appendix~\ref{app:roman} explains how we estimate the expected error on the UVLF for the different Roman configurations. Figure~\ref{fig:roman_uvlf_errors} shows the result, comparing the UVLF of our joint fit with the data it was fitted to and with the precision we expect Roman to reach. In the baseline case, Roman Deep reaches its best precision, $3.1\%$, at $z\simeq6.75$. Medium, instead, trades redshift coverage and depth for area: with $126\times$ the area of Deep, it reaches a better $2.1\%$, but only over $7.7<z<8.3$ and only for galaxies brighter than $M_{\rm UV}\simeq-21.6$.
Deep is sample-variance limited at the faint end below $z\simeq10$ and Poisson limited everywhere above: its footprint holds many faint galaxies, whose Poisson error falls below $b\sigma_V$, but few bright ones, whose error is set by their number. Medium, instead, is limited by the systematic floor.
The optimistic scenario almost doubles the magnitude bins, from $76$ (8) to $136$ (18) for Deep (Medium), but the bins it adds hold few galaxies, especially for the Deep field. Medium, with its larger area, is the tier for which the bright-end assumptions matter most: its bins hold thousands of galaxies down to the baseline bright edge, and still $\mathcal{O}(10)$ in its brightest optimistic bin.

In Appendix~\ref{app:forecast_roman_fisher} we also describe how we compute the Fisher matrix. Roman Deep alone improves on JWST for five of the seven parameters of the UVLF (not on $\beta_\star$ and $\log_{10}\epsilon_\star$), while Roman Medium alone constrains none of them, since its limited redshift coverage cannot break the backbone degeneracies. Combined with JWST, Medium improves the backbone errors by $\sim 1.5\times$ over JWST alone, and Deep by $1.5$\,-\,$3.5\times$, with the best improvements on $\sigma_{\rm acc}$ and $\log_{10}M_c$. In the optimistic case, the bright bins added to Medium raise its gains to $1.4$\,-\,$2.3\times$, most on $\sigma_{M_{\rm UV}}$ and $\log_{10}\epsilon_\star$: the brightest galaxies separate the normalisation of the efficiency from the scatter, which the baseline bins leave degenerate, but they lie where our model is extrapolated. 
The redshift growth of the star-formation scatter, $\sigma_{\rm acc}$, is the single quantity Roman improves most. The high-mass slope of the star-formation efficiency, $\beta_\star$, is instead the parameter Deep improves least: combined with JWST, only by $1.5\times$ ($1.6\times$ for Medium in the optimistic case). The limiting factor in constraining this parameter is not the survey itself, but the halo population it samples: $\beta_\star$ is sensitive to halos above the characteristic mass $M_c\simeq8.5\times10^{11}\,M_\odot$, which lies above the exponential cutoff of the HMF throughout our redshift range. Thus, $\beta_\star$ parametrises a mass range that is sparsely populated at $z>6$: even in the brightest Roman bins, only $4$\,-\,$18\%$ of the galaxies live in halos above $M_c$, and none at $z\gtrsim11$. At these redshifts, in our model the brightest galaxies are mostly lower-mass galaxies scattered upward, rather than galaxies on the mean relation of massive halos, which would carry information on $\beta_\star$. The Deep+JWST and (Medium optimistic)+JWST forecasts are shown in Fig.~\ref{fig:forecast}.

Finally, Roman will barely improve the constraints on the \Ha\ sector, because the two sectors of our posterior are nearly orthogonal (\S\ref{sec:results_joint_sep}): no line parameter gains more than $2\%$. Therefore, a rest-UV survey cannot calibrate the line sector: this requires an emission-line experiment, such as SPHEREx.

\vspace*{-.4cm}
\subsection{SPHEREx}
\label{sec:forecast_spherex}
\vspace*{-.2cm}

SPHEREx observes in six linear-variable-filter bands with resolving powers
$R = \{41, 41, 41, 35, 110, 130\}$ over $0.75$\,-\,$5.0$~\micron, in $6.2''$ pixels~\cite{Bock:2025ijl}. It maps the full sky and, on every orbit, repeats the observations over two fields near the ecliptic poles; designed for LIM, these deep fields, $200$~deg$^2$ in total, reach a surface-brightness sensitivity per pixel about $7\times$ better than the full-sky survey~\cite{Bock:2025ijl}. Within this wavelength range, H$\alpha$ can be observed up to $z=6.6$; we perform our analysis over the range $4<z<6.6$, which we divide into six bins, each within a single $R$ band (Table~\ref{tab:spherex_snr}). This range lies almost entirely within that of the \Ha LFs we fit (\S\ref{sec:data_half}), so over the SPHEREx window our model is calibrated rather than extrapolated. SPHEREx also observes other lines up to higher $z$; we discuss their modelling and analysis in our follow-up paper~\cite{Libanore:2027}.

\begin{figure*}[ht!]
    \centering
    \includegraphics[width=\linewidth]{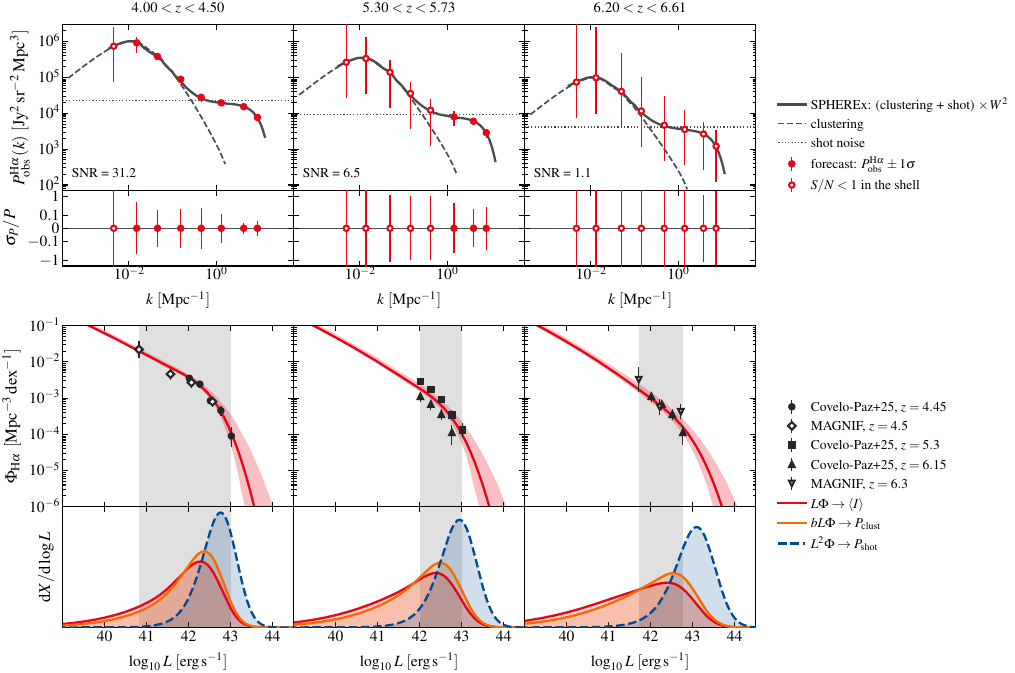}
    \caption{SPHEREx observables in three redshift bins, one per band ($R=35$, $110$ and $130$). {\it Top:} the \Ha\ power spectrum of our model for the SPHEREx deep survey. Lines show the model: clustering (dashed), shot noise (dotted), and their sum including the instrument window of pixel, spectral channel and PSF (solid). Points show the forecast measurement in shells of $|k|$ of width $\Delta\log_{10}k=0.5$; open points have $S/N<1$ in their shell. Each panel gives the total $S/N$ of the bin (Table~\ref{tab:spherex_snr}). The lower part of each panel shows the relative error: it is largest at the lowest $k$, where the modes are few, stays roughly constant while the clustering signal falls about as fast as the number of modes grows, reaches its minimum once the signal flattens at the shot-noise level, and rises again where the window suppresses the signal but not the noise. {\it Middle:} the \Ha\ LF of our model (median and $68\%$ band), with the measured \Ha\ LFs whose redshift windows overlap the bin; the grey band is the luminosity range these data probe. {\it Bottom:} the normalised luminosity kernels of the three LIM observables: $L_{\Ha}^{\rm obs}\Phi_{\Ha}$ for the mean intensity, $b_hL_{\Ha}^{\rm obs}\Phi_{\Ha}$ for the clustering term and $(L_{\Ha}^{\rm obs})^2\Phi_{\Ha}$ for the shot noise. }
    \label{fig:spherex_kernel}
\end{figure*}

As a LIM experiment, SPHEREx is sensitive to the mean intensity of the line,
\begin{equation}
  \langle I_{\Ha}\rangle(z)=\frac{c}{4\pi\,\nu_{\Ha}H(z)}\int{\rm d}M_h\,\frac{{\rm d}n}{{\rm d}M_h}\,\langle L_{\Ha}^{\rm obs}(M_h,z)\rangle,
  \label{eq:spherex_meanI}
\end{equation}
with $c$ the speed of light, $\nu_{\Ha}$ the rest-frame frequency of the line, and $\langle L_{\Ha}^{\rm obs}\rangle$ the mean observed (dust-attenuated) luminosity at fixed halo mass, i.e.,~the mean of the log-normal distribution of \S\ref{sec:model_half}. The mean intensity alone is hard to measure, being degenerate with continuum foregrounds and the instrumental zero level; its fluctuations, measured by the power spectrum $P_{\rm obs}(k)$, are a more robust observable. Appendix~\ref{app:spherex} describes how we model the power spectrum (clustering and shot-noise) and the noise, and how we implement it in \textsc{oLIMpus}~\cite{Libanore:2025wtu}. 
The top row of Fig.~\ref{fig:spherex_kernel} shows the resulting power spectrum and its forecast errors. We include no source of noise other than the instrumental one. Interloper lines would not change these uncertainties appreciably, since the instrumental noise exceeds the \Ha\ shot noise by orders of magnitude, but they would add power that an \Ha-only model would misattribute, chiefly from [O\,III] and H$\beta$ at $z\simeq5.6$\,-\,$9$ and from Paschen and [S\,III] lines at lower redshift. Furthermore, AGN may also contribute significantly to the H$\alpha$ power spectrum measured by SPHEREx: Ref.~\cite{Ogata2026} show using IllustrisTNG-based models that accreting black holes may produce 40\,-\,60\% of the mean H$\alpha$ intensity near cosmic noon and dominate the shot-noise signal at $z \lesssim 4$, boosting the signal above the SFR-only predictions presented here.
We defer their modelling, together with interlopers, continuum foregrounds and masking, to a follow-up paper~\cite{Libanore:2027}.

\begin{figure*}[ht!]
    \centering
    \includegraphics[width=\linewidth]{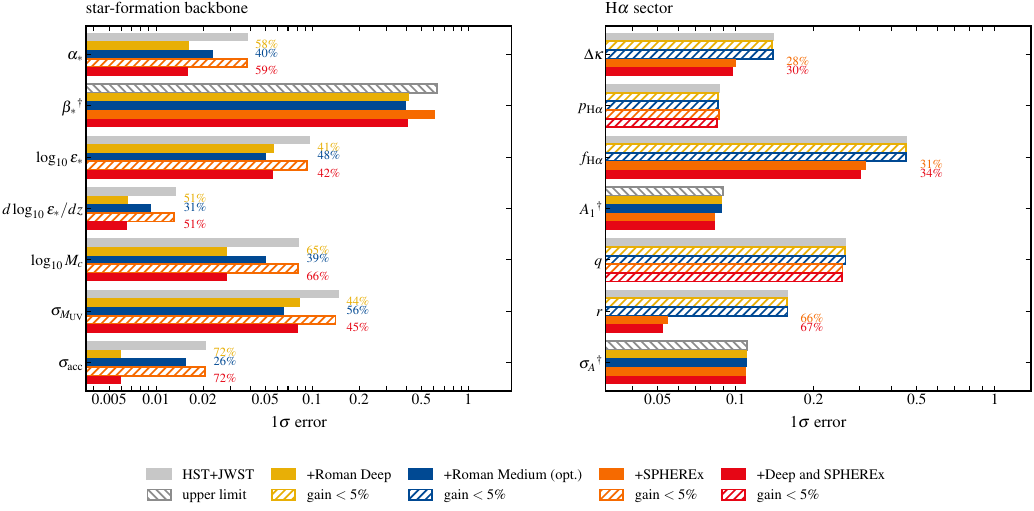}
    \caption{$1\sigma$ errors on the parameters of the star-formation backbone (left) and of the H$\alpha$ sector (right) from HST and \JWST\ (grey), and after adding the Roman Deep and Medium-optimistic tiers of \S\ref{sec:forecast_roman}, the SPHEREx deep survey, or both. Percentages are the error reductions relative to HST and \JWST; bars hatched in colour mark reductions below $5\%$. HST and \JWST\ bound $\beta_\star$, $A_1$ and $\sigma_A$ only from above: for them, the open grey bar is the standard deviation of the posterior, not a $1\sigma$ error, and the forecast errors, which combine the new data with a Gaussian approximation of that posterior, are indicative and carry no percentage. $\beta_1$ is not shown, since an H$\alpha$ forecast constrains it only through its correlations with the other parameters; all parameters are kept in the Fisher matrices. The SPHEREx forecast uses every mode up to the resolution limit and no foregrounds, and is therefore optimistic; the text gives the gains with the modes cut at $k_{\rm max}=0.5$~Mpc$^{-1}$. \vspace*{-.3cm}}
    \label{fig:forecast}
\end{figure*}

Figure~\ref{fig:spherex_kernel} also highlights how the three LIM observables depend on different powers of the line luminosity: the mean intensity on $L_{\Ha}^{\rm obs}$, the clustering term on $b_hL_{\Ha}^{\rm obs}$, with $b_h$ the bias of the host halo (App.~\ref{app:spherex}), and the shot noise on $(L_{\Ha}^{\rm obs})^2$. Each is therefore sensitive to galaxies of different luminosity. The bottom row shows the kernels of these quantities, and the grey band in the middle row the luminosity range of the \Ha LFs we fit in \S\ref{sec:fit}. Below $z\simeq5.3$, the SPHEREx signal is carried by galaxies the \Ha LF has measured: in our model, $80$\,-\,$90\%$ of each kernel lies inside its range. Above $z\simeq5.3$, instead, $40$\,-\,$50\%$ of the mean intensity and $30$\,-\,$40\%$ of the clustering come from galaxies fainter than the faintest bin of the \Ha LF, as expected for an intensity-mapping survey. 

The shot noise probes the opposite end: up to $55\%$ of it comes from galaxies brighter than the brightest bin of the \Ha LF. Its forecast is also the most model-dependent, both AGN may dominate the H$\alpha$ signal in this regime \cite{Ogata2026}, and because for a log-normal scatter of $\sigma$~dex the second moment grows as $e^{2(\ln10\,\sigma)^2}$. Ref.~\cite{Kovetz:2026xfs} exploits this sensitivity: propagating the burstiness inferred from JWST to the LIM shot noise, they find that it increases the shot noise with respect to the standard prescription~\cite{Bernal:2019jdo} by a line-dependent factor, so that the redshift evolution of the shot noise constrains the amplitude and mass dependence of the burstiness. We do not include this factor explicitly, but our shot noise is not that of the standard prescription either: being the second moment of the \Ha\ LF itself, within the luminosity range the LF measures it is fixed by the data, whatever the origin of the scatter. In fact, our fitted \Ha\ scatter at fixed halo mass, $\simeq0.46$~dex at $z\simeq6$, is already larger than the $\sim0.3$~dex of standard forecasts. What our model lacks is the mass dependence of the burstiness and, above all, a physical description of the bright tail beyond the measured range, from which about half of our shot noise comes as an extrapolation.

Finally, dust also shapes which galaxies contribute to the LIM signal. In our joint fit, the H$\alpha$ attenuation switches on at $\lsfr\simeq0.7$ at $z\simeq4.3$, moving to higher SFR with redshift because $r<0$. In observed luminosity, the switch-on lies at $\log_{10}L^{\rm obs}_{\Ha}\simeq41.6$\,-\,$42.1$, close to the peak of the intensity kernel, below it at $z\simeq4$ and above it at $z\simeq6$, so that the kernel straddles it. Above the switch-on, the observed luminosity grows as ${\rm SFR}^{\,p_{\rm eff}}$, with $p_{\rm eff}=p_{\Ha}-0.4q\simeq0.90<p_{\Ha}$, which compresses the bright end. For the LIM observables, this implies that the mean intensity is set mostly by moderately attenuated galaxies, while the shot noise is the observable most affected by dust.

Our \Ha\ model differs from that of the forecast of Ref.~\cite{Gong2017}, which converts the SFR into H$\alpha$ with the linear calibration of Ref.~\cite{Kennicutt1998} and ties the SFR to $M_h$ with mean relations calibrated on simulations. At $z\simeq4$\,-\,$5$ our intrinsic \Ha\ luminosity density is $\sim 0.2$~dex higher, despite our galaxies emitting less H$\alpha$ per unit SFR than the Kennicutt relation at the population level (Fig.~\ref{fig:sfrd}), because our SFRD exceeds the one they adopt; in addition, the population-averaged attenuation of our galaxies, $\langle A_{\Ha}\rangle\simeq0.4$~mag, is smaller than their constant $1$~mag, so that our observed mean intensity is $2.6\times$\,-\,$4.0\times$ theirs, the ratio growing with redshift.

To conclude this section, we compute the Fisher matrix, described in  App.~\ref{app:forecast_spherex_fisher}. Of the two SPHEREx surveys, the deep one gives tighter constraints than the all-sky one despite its smaller volume, thanks to its lower instrumental noise, hence we take it as our baseline. 

\noindent
Figure~\ref{fig:forecast} shows the resulting $1\sigma$ errors including the JWST prior. SPHEREx constrains mainly three quantities: the redshift slope of the \Ha\ dust attenuation $r$ ($2.91\times$), the normalisation of the \Ha\,-\,SFR relation $\Delta\kappa$ ($1.39\times$), and the amplitude of the \Ha-specific scatter $f_{\Ha}$ ($1.44\times$). Adding Roman Deep raises the three main gains to $3.05\times$, $1.44\times$ and $1.51\times$ respectively, through the correlations between the UV and \Ha\ sectors.

These gains are optimistic: we take the shot noise to be independent of $k$ and use all modes up to the resolution limit; the constraint on $r$, in particular, comes mostly from the shot-noise dominated modes. With the modes cut at $k_{\rm max}=0.5$~Mpc$^{-1}$, the three gains drop to $1.18\times$, $1.10\times$ and $1.15\times$. The forecast does not constrain $\beta_1$ (the redshift trend of the intrinsic decrement) directly, since this parameter requires measuring H$\beta$ as well. 
Finally, SPHEREx does not constrain $p_{\Ha}$. For the H$\alpha$ power spectrum, a change in $p_{\Ha}$ acts almost as a change in the normalisation $\Delta\kappa$,
so the power spectrum constrains only a combination of the two; above the dust switch-on, moreover, $p_{\Ha}$ enters only through $p_{\rm eff}=p_{\Ha}-0.4q$. Together with \S\ref{sec:forecast_roman}, this means that neither a rest-UV survey nor the H$\alpha$ auto-power spectrum can measure the slope of the H$\alpha$\,-\,SFR relation: for now it remains a JWST-only quantity, on which a multi-line analysis will provide further information~\cite{Libanore:2027}.


\vspace*{-.4cm}
\section{Conclusions}
\label{sec:conclusions}
\vspace*{-.2cm}

\JWST\ has opened the first billion years to population studies: its UVLFs currently reach $z\simeq14$ and $M_{\rm UV}\simeq-12$, and reveal an excess of bright galaxies~\cite{Harikane2023,Donnan2023a,Donnan2023b,PerezGonzalez2023,Leung2023,Bouwens2023a,Adams2024,McLeod2024,Finkelstein2024,Casey2024,Willott2024,Robertson:2023nyv,Donnan2024,Harikane2025,Whitler2025,Atek2026}, the first \Ha LFs at $z>4$ are now available~\cite{CoveloPaz2025,Fu2025,Lin2025}, and the spectra of individual galaxies are being used to infer the burstiness of star formation across the population~\cite{Austin:2025hxd,Munoz:2026gxp}, as well as other properties, e.g.,~the gas-phase metallicity~\cite{Nakajima2023,Curti2024,Sanders2024}. 

Interpreting this growing and diverse set of observables requires a single, consistent model of the galaxy population. In this paper, we built such a framework: a phenomenological model of star formation, UV and H$\alpha$ emission and dust attenuation, which predicts jointly the rest-frame UVLF, the \Ha LF and the Balmer decrements (\Ha/\Hb). We chose a phenomenological approach so that our model is fast enough to be sampled with an MCMC. Each relation of our model has a mean and a scatter, combined consistently when needed. The model can be easily extended to include other lines or observables. Overall, $15$ parameters describe the star-formation backbone, the H$\alpha$ emission and its attenuation. 

Extending \textsc{gallumi}~\cite{Sabti:2021xvh} within \textsc{MontePython}~\cite{Brinckmann:2018cvx}, we fitted the model jointly to HST and \JWST\ data: the UVLFs at $4<z<13$, the \Ha LFs at $4<z<6.6$ and the Balmer decrements at $4<z<7$. We selected the datasets such that their overlaps are minimal. We included the lensed \Ha LF, but left out the lensed UVLF, whose impact we explore in Appendix~\ref{app:lensing}. 

Our joint fit provides several insights into the high-redshift galaxy population. On the star-formation side, in agreement with Ref.~\cite{Bregou:2026} (see Fig.~\ref{fig:scatter_z}), the \JWST\ data require the scatter in $M_{\rm UV}$ to grow with redshift, $\sigma_{\rm acc}=0.238^{+0.020}_{-0.021}$~mag, excluding a constant scatter, which the HST data alone would allow; this holds whether the UV dust correction above $z=8$ uses the slopes measured by \JWST, as in our baseline, or keeps those of HST at $z=8$. Since we fix the UV attenuation, as in Refs.~\cite{Sabti:2021xvh,Bregou:2026}, this is also the scatter of the SFR at fixed halo mass. We tie its growth to the specific halo accretion rate, while Ref.~\cite{Bregou:2026} explores other forms and interprets it in terms of burstiness; our analysis remains agnostic about its origin. Its consequence is that the efficiency of the median galaxy declines towards high redshift, by $\simeq0.74$~dex between $z=5$ and $12.5$ at fixed halo mass, while the mean efficiency changes by only $\simeq0.15$~dex: the excess of bright galaxies is accommodated by a broader distribution of SFRs around an almost non-evolving mean, in line with the non-evolving stellar-to-halo mass relation of Ref.~\cite{Nikolic2026}. The largest tension lies outside the fit: the HST UVLF at $z=10$, which we do not fit, disagrees with the \JWST-anchored model. 
This discrepancy persists after we vary the UV dust correction adopted (Appendix~\ref{app:hst}). 

We find the UV and H$\alpha$ sectors of the posterior to be almost independent, most likely because the current H$\alpha$ data are far less constraining than the UV ones.

On the H$\alpha$ side, the fit points to two departures from the standard calibration of Ref.~\cite{Kennicutt1998}. First, we find a hint that the H$\alpha$\,-\,SFR relation is superlinear, $p_{\Ha}=1.19^{+0.09}_{-0.08}$, with unity excluded at $95\%$ in our baseline model (Appendix~\ref{sec:aha_tie}): this implies that the H$\alpha$-to-UV ratio grows with SFR, and that low-SFR galaxies emit less H$\alpha$ than their UV implies. Among the possible explanations are burstier star formation in low-mass halos, which makes low-SFR galaxies more likely to be observed in the UV after a burst, and an ionizing-photon production efficiency that grows with SFR. 
Second, the H$\alpha$ luminosity scatters more than the SFR, so that the median galaxy lies below the average one: at the pivot, $\Delta\kappa=-0.11^{+0.11}_{-0.15}$~dex and the median galaxy emits about three quarters of the H$\alpha$ its UV implies, while the average H$\alpha$ luminosity, which is what the calibration of Ref.~\cite{Kennicutt1998} describes, follows it. Integrated over the population, which is dominated by low-SFR galaxies, the calibration of Ref.~\cite{Kennicutt1998} recovers only $\sim80\%$ of the SFRD. Part of the larger H$\alpha$ scatter follows from the superlinear relation itself; the rest may reflect bursty star formation, or galaxy-to-galaxy variations of the stellar populations, the dust, the ionizing efficiency and the escape fraction, which our analysis cannot separate.

We then forecast what Roman and SPHEREx will add to this picture. Roman's Deep tier improves the star-formation parameters by $1.5$\,-\,$3.5\times$, most of all the redshift growth of the scatter; its Medium tier, despite its large area, selects galaxies only over $7.7<z<8.3$ and adds $1.1$\,-\,$1.5\times$, rising to $2.3\times$ on $\sigma_{M_{\rm UV}}$ if AGN can be removed down to an observed $M_{\rm UV}=-24$. In the baseline case, neither breaks the degeneracy between the efficiency and the scatter. SPHEREx, instead, is sensitive, through its mean intensity, to H$\alpha$ emitters fainter than those the \Ha LF measures and, through its shot noise, to brighter ones. Our model predicts an H$\alpha$ mean intensity $2.6\times$\,-\,$4.0\times$ that of earlier forecasts~\cite{Gong2017} at $z\simeq4$\,-\,$5$. In an idealised forecast, performed with a new version of \textsc{oLIMpus}~\cite{Libanore:2025wtu}, the SPHEREx measurement of the H$\alpha$ power spectrum will mainly tighten the normalisation $\Delta\kappa$, the line scatter $f_{\Ha}$ and the redshift evolution of the dust attenuation, $r$. Neither survey constrains the slope $p_{\Ha}$, which remains a \JWST\ measurement. Although we focused on H$\alpha$, SPHEREx will also observe H$\beta$, [O\,\textsc{iii}] and [O\,\textsc{ii}], and measure their cross-correlations~\cite{Gong2017,Ambrose:2026ien}. Our model extends consistently to these lines~\cite{Libanore:2027}, which \JWST\ measures both as LFs of [O\,\textsc{iii}]+H$\beta$ emitters at $z\simeq7$\,-\,$9$~\cite{Meyer2024,Meyer2026} and in the spectra of individual galaxies~\cite{Shapley2023,Nakajima2023,Curti2024,Sanders2024,Sanders_2025}; including them will tighten the constraints.

Our model has limitations that future data will make relevant. At fixed halo mass, it draws the H$\alpha$ and UV luminosities from the same fluctuation, fixing their correlation at unity: this leaves the LFs and the mean intensity unaffected, but not the cross-correlations between lines, so a partly decorrelated line component is its natural extension. Its scatter is log-normal and independent of halo mass, which matters most for the SPHEREx shot noise, about half of which comes from galaxies brighter than those the \Ha LF measures. The emission timescales of the different tracers could be modelled explicitly, as in Refs.~\cite{Munoz:2026gxp,Kovetz:2026xfs}, and galaxy-by-galaxy H$\alpha$-to-UV ratios included; the scatter could depend on halo mass, and the initial mass function and the dust law could be allowed to vary. We leave these extensions to future work, once the data become sensitive to them.

With \JWST\ now resolving the first billion years, and Roman and SPHEREx about to add their bright and faint ends, the high-redshift galaxy population is turning from an extrapolation into a measurement: the framework presented here is ready to read these data together.

\begin{table*}[t]
\centering
\caption{The MCMC runs of this paper. ``Change'' gives what differs from the reference run of the same sector (UV, H$\alpha$ or Joint); the H$\alpha$ runs fix the SFR backbone to the medians of the UV run. $\chi^2/N_{\rm fit}$ is the $\chi^2$ of the best-fit sample over the $N_{\rm fit}$ data points the run fits. The likelihood of the runs that fit the decrements include a normalisation term, so $\chi^2\neq -2\ln\mathcal{L}$.}
\label{tab:runs}
\small
\begin{tabular}{llllc}
\hline
Run & Data & Change & Used in & $\chi^2/N_{\rm fit}$ \\
\hline
Joint (baseline) & UVLF (no lensed), \Ha LF, decrements & -- & \S\ref{sec:fit} & 124.6/168 \\
Joint, $p_{\rm H\alpha}=1$ & baseline & $p_{\rm H\alpha}=1$ & App.~\ref{app:halpha} & 133.1/168 \\
Joint, no lensed \Ha LF & baseline without lensed \Ha LF &
lensed \Ha LF removed & App.~\ref{app:halpha_lensed} & $120.6/161$ \\
Joint, lensed &  baseline including lensed UVLF & lensed UVLFs added & App.~\ref{app:lensing} & 170.9/193 \\
UV & HST ($z\le8$), JWST & App.~\ref{app:hst}  & \S\ref{sec:fit_results} & 56.6/79 \\
UV, HST & HST ($z\le10$) & no JWST; $\beta$ held above $z=8$ & App.~\ref{app:hst} & 37.6/61 \\
UV, $\beta$ held & HST ($z\le8$), JWST & $\beta$ held above $z=8$ & App.~\ref{app:hst} & 60.0/79 \\
UV, HST, Cullen & HST ($z\le10$) & no JWST; Cullen+24 $\beta$ above $z=8$ & App.~\ref{app:hst} &  41.7/61 \\
H$\alpha$ & \Ha LF, decrements & backbone fixed to UV &  App.~\ref{app:halpha} & 67.7/89 \\
H$\alpha$, $n_{\rm att}$ & \Ha LF, decrements & $n_{\rm att}$ free & App.~\ref{app:halpha} & 67.8/89 \\
H$\alpha$, C00 & \Ha LF, decrements & $A_{\rm H\alpha}$ tied to $A_{\rm UV}$ (C00) & App.~\ref{app:halpha} &  81.6/89 \\
H$\alpha$, eq & \Ha LF, decrements & $A_{\rm H\alpha}$ tied to $A_{\rm UV}$ (equal) & App.~\ref{app:halpha} &  79.4/89 \\
H$\alpha$, NP & \Ha LF, decrements & non-parametric SFRs (Tsujita) & App.~\ref{app:halpha} &  67.5/89 \\
H$\alpha$, 42.5 & \Ha LF, decrements & \Ha LF cut at $\log L=42.5$ & App.~\ref{app:halpha} & 61.9/82 \\
\hline
\end{tabular}
\end{table*}

\vspace*{-.4cm}
\begin{acknowledgments}
\vspace*{-.2cm}

Our code can be found here: \url{https://github.com/slibanore/JWST-anchor}, including the data used in this work and notebooks to re-run the analysis. All data in our repository have been extracted from public releases; the data in Ref.~\cite{Sandles2024} were digitized. If you are interested in adding other datasets, get in touch: we will be happy to collaborate to extend the analysis.  

The authors thank Emily Bregou, Julian Mu\~noz, Eleonora Vanzan, Hovav Lazare, Simon Liu, and Jason Sun for discussions. 

SL is supported by the grant STFC SO Large Project Award (UKRI1164). SL thanks UPenn for hospitality during the initial stages of this work; the visit was funded by the BGU/Philadelphia academic bridge grant.
AL acknowledges support from NASA Roman grant 80NSSC26K0183, and the U.S.--Israel
Binational Science Foundation (BSF grant 2024193). 
EDK acknowledges support from the U.S.--Israel
Binational Science Foundation (NSF-BSF grant 2022743 and BSF grant
2024193) and the Israel National Science Foundation (ISF grant 3135/25),
as well as from the joint Israel--China program (ISF--NSFC grant
3156/23).
\end{acknowledgments}


\appendix

\vspace*{-.4cm}
\section{MCMC runs and lensed UV luminosity functions}
\label{app:lensing}
\vspace*{-.2cm}

Table~\ref{tab:runs} lists all the MCMC runs of this paper, with their convergence and goodness of fit; the other appendices discuss them. In this appendix, we discuss the effect of including the lensed UVLFs.

\begin{figure}[t]
    \centering
    \includegraphics[width=\linewidth]{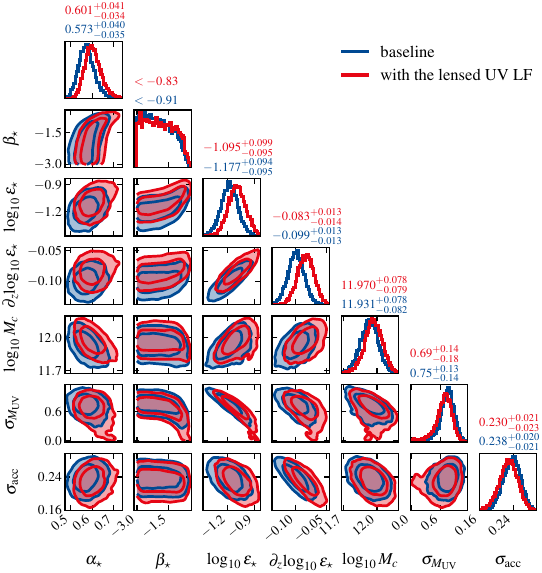}
    \caption{Posteriors of the SFR parameters (the \Ha\ posterior is in Fig.~\ref{fig:Ha_ellipses}) for the baseline joint fit and for the
    same fit with the lensed UVLFs of Refs.~\cite{Bouwens:2022ojz,Atek2026} added. Contours enclose $68\%$ and $95\%$ of the posterior; above each diagonal panel, the median and $68\%$ interval of each run, in its colour ($95\%$ upper limit for $\beta_\star$). We labeled $\partial_z\log\epsilon_\star\equiv{\rm d}\log_{10}\epsilon_\star/{\rm d}z$. \vspace*{-.3cm}}
    \label{fig:joint_posterior}
\end{figure}

On top of the UVLF analysed in the main text, lensed data are available: Ref.~\cite{Bouwens:2022ojz} measured the UVLF of galaxies lensed by the six Hubble Frontier Fields clusters at $z=3.8$ and $4.9$, and GLIMPSE~\cite{Atek2026}, a JWST survey, at $z=7$ behind one of the same clusters. We do not include these data in the baseline analysis, for the reasons given in Appendix~\ref{app:lensing_why}; nevertheless, here we show how the joint fit changes when they are included. Figure~\ref{fig:joint_posterior} compares the posterior on our model in the baseline case with the posterior including the lensed UVLFs. 

The fit including lensing is good, $\chi^2 = 170.9$ for $178$ degrees of freedom ($p = 0.64$), and
converged. The \Ha\ sector
moves by at most $0.3\sigma$, further confirming the orthogonality between the two sectors, while the SFR backbone moves by up to $1.2\sigma$, in ${\rm d}\log_{10}\epsilon_\star/{\rm d}z$. 
The direction of the backbone shift is the expected one: lensing reaches magnitudes the blank fields do not, so the faint-end slope of the SFR efficiency is measured directly rather than mimicked by scatter. $\alpha_\star$ steepens, $\sigma_{M_{\rm UV}}$ falls, and $\log_{10}\epsilon_\star$ rises to compensate.

In the baseline analysis, the $z=4.9$ sample of Ref.~\cite{Bouwens:2022ojz} gives the largest residual among the lensed samples in the out-of-sample check, with $\chi^2 = 34.5$
on $9$ points. Running the MCMC including this dataset reduces the residual only to $25.2$ ($\chi^2/n=2.8$), with the model absorbing part of the excess by moving the backbone, but the residual is not fully removed. We read this as a genuine inconsistency between that dataset and the
rest of the compilation rather than a failure of the model, and note that the neighbouring $z=3.8$ sample from the same survey is fitted at $\chi^2/n=0.78$ in sample and $0.73$ out of sample.
Moreover, adding the lensed data does not reduce the disagreement with the HST data at $z=9$ and $z=10$ discussed in Appendix~\ref{app:hst}: the higher $\log_{10}\epsilon_\star$ and the less negative redshift slope ${\rm d}\log_{10}\epsilon_\star/{\rm d}z$ change the shape of the high-redshift UVLF, but leave it above the HST points, which lie below those of Ref.~\cite{Donnan2024}.

\vspace*{-.4cm}
\subsection{Why the baseline excludes lensed UVLFs}
{\label{app:lensing_why}}
\vspace*{-.2cm}

Three reasons led us to exclude the lensed UVLFs:
\begin{enumerate}
\item {\it The likelihood does not model the correlated magnification systematic.} One of the clusters observed by Ref.~\cite{Bouwens:2022ojz} is also the GLIMPSE field~\cite{Atek2026}, and four of them are observed by the lensed \Ha\ sample of Ref.~\cite{Fu2025}, included in our baseline. Systematics in modelling the cluster mass distribution would propagate to all the lensed datasets, while our
likelihood treats each dataset as independent; including the lensed UVLFs
would couple the UV and \Ha\ sectors through an unmodelled 
systematic.

\item {\it The backbone shift is driven by a few data points.} Lensed UVLF data are few and affected by 
magnification uncertainties, size-dependent completeness corrections and model-dependent assumptions in characterizing the mass distribution. Allowing them to move $\alpha_\star$ and
${\rm d}\log_{10}\epsilon_\star/{\rm d}z$ places
more weight on them than we are willing to defend.

\item {\it An internal inconsistency within the lensed sample.} The data from Ref.~\cite{Bouwens:2022ojz} present some residual from our fit at $z=4.9$ and disagree with the HST data at $z\geq9$; this is are not reduced when we fit them.
\end{enumerate}

\vspace*{-.4cm}
\section{HST against \texorpdfstring{\JWST}{JWST}}
\label{app:hst}
\vspace*{-.2cm}

The largest residual in the baseline analysis, as well as in the case discussed in Appendix~\ref{app:lensing}, is the HST
sample at $z=10$, $\chi^2 = 103.8$ on five points out of sample. This is not a model failure:
comparing the two datasets directly at matched magnitudes, the JWST UVLF of Ref.~\cite{Donnan2024} exceeds the HST one by factors of
$2.7$\,-\,$5.2$, a discrepancy reaching $2.9\sigma$ at $M_{\rm UV} = -19.25$ with the errors of both combined. The
model follows the data it was fitted to: fitted to the HST compilation alone, it reproduces the $z=10$ points and misses Ref.~\cite{Donnan2024} at $z\geq10$ instead. The disagreement is between the
measurements, and is specific to $z=10$. 

The disagreement does not come from the UV dust correction either. Both datasets are dereddened with the same correction, a function of redshift and observed magnitude (\S\ref{sec:model_dust}): any such correction moves the two at the same observed magnitude by the same amount, leaving their ratio unchanged. What the correction changes is the model the data are compared with: with $\beta$ held at its $z=8$ value above it, the out-of-sample $\chi^2$ of the HST $z=10$ points is $62.7$ rather than $103.8$. Correcting the two datasets differently would not remove the disagreement either, and would not be physical, since galaxies of the same redshift and magnitude have one mean slope. 

\vspace*{-.4cm}
\subsection{Redshift-dependent scatter}
\label{sec:results_uvlf_phys}
\vspace*{-.2cm}

Fitting only HST or including the JWST data leads to different conclusions about the redshift evolution of the SFR\,-\,$M_{\rm UV}$ scatter of Eq.~\eqref{eq:sigacc}. Propagating the baseline posterior gives the median and $68\%$ band of Fig.~\ref{fig:scatter_z}, with $\tilde\sigma_{M_{\rm UV}}$ rising from $0.78$~mag at $z=5$ to $1.95$~mag at $z=12.5$. This implies that the observed bright end is dominated by galaxies in lower-mass halos scattered upward, the mechanism invoked to explain the
abundance of UV-bright galaxies found by \JWST\ at $z\gtrsim10$~\cite{Shen2023,Sun2023,Munoz:2026gxp}. We verified that the growth is driven by the \JWST\ data: fitted to the HST compilation over $4\leq z\leq10$, the model gives $\sigma_{\rm acc}<0.13$ ($95\%$), consistent with a scatter constant in redshift. 

We verified that the growth is not an artefact of the UV dust correction. Holding $\beta$ at its $z=8$ value above $z=8$ removes up to $0.9$~mag more dust from the bright galaxies at $z\geq10$, and so makes the intrinsic bright end at those redshifts brighter and flatter, which a growing scatter would also produce. With that correction we still find $\sigma_{\rm acc}=0.267^{+0.019}_{-0.020}$~mag, $1.4\sigma$ above our baseline value; the fitted data prefer the slopes of Ref.~\cite{Cullen2024} slightly, with a total $\chi^2$ lower by $3.4$ for the same number of parameters, $2.3$ of which from the \JWST\ bins. 

One caveat is the functional form of the evolution, which we tie to the specific halo accretion rate, Eq.~\eqref{eq:sigacc}: a different form would draw a different curve through the same data. Our result nevertheless agrees with that of Ref.~\cite{Bregou:2026}, which assumes a different form and explores different models: in both cases, the data require the scatter to grow with redshift.


\vspace*{-.4cm}
\section{Checks on the H\texorpdfstring{$\alpha$}{alpha} sector}
\label{app:halpha}
\vspace*{-.2cm}

\begin{figure}[t]
    \includegraphics[width=\linewidth]{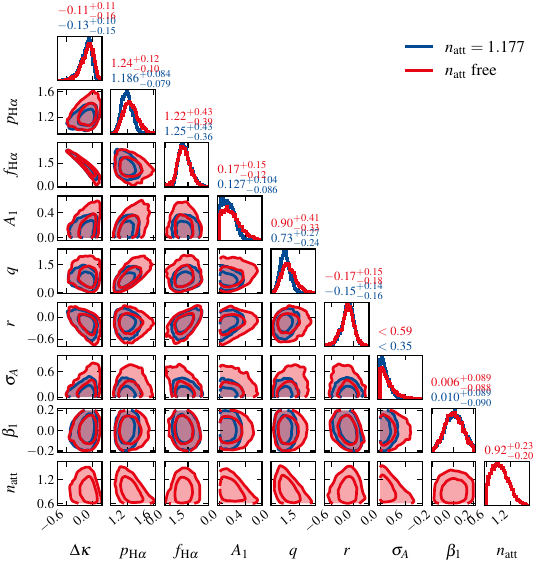}
    \caption{Posterior of the H$\alpha$-sector parameters, with the star-formation backbone held at the medians of the UV-only
    posterior, for the attenuation index fixed at $n_{\rm att}=1.177$ and sampled with the prior
    $\mathcal{N}(1.177,0.25)$. Contours enclose $68$ and $95\%$ of the posterior; above each diagonal panel, the median and $68\%$ interval of each run, in its colour ($95\%$ upper limit for $A_1$ and $\sigma_A$).\vspace*{-.4cm}}\label{fig:Ha_ellipses}
\end{figure}

Figure~\ref{fig:Ha_ellipses} shows the posteriors for the H$\alpha$ sector parameters.
As discussed in \S\ref{sec:fit_results}, we find a superlinear $p_{\Ha} = 1.193^{+0.088}_{-0.082}$, with $0.7\%$ of the
posterior below unity and a $95\%$ lower limit of $1.061$. We checked what happens to the fit if instead we hold
$p_{\Ha}=1$: in this case, the fit worsens by $\Delta(-2\ln\mathcal{L}) = 5.5$ ($2.3\sigma$ for one parameter). 
This cost is shared between the lensed \Ha LF of Ref.~\cite{Fu2025} and the Balmer decrement: the constrained fit lowers $q$ from $0.72$ to $0.42$, and the whole dust law with it.
When $p_{\Ha}$ is fixed, moreover, $f_{\Ha}$ rises from
$1.18$ to $1.67$, $\Delta\kappa$ becomes correlated also with the dust parameters $q$ and $r$, and the error on $\Delta\kappa$ grows by about $50\%$. Meanwhile, the $95\%$ upper limit on $A_1$ falls to $0.25$~mag, with $54\%$ of its posterior in the lowest $2\%$ of its range (against $41\%$ in the baseline). We conclude that the \Ha LF can be reproduced either by a steep median relation or by a large scatter, and if the first is forbidden by fixing $p_{\Ha}$, the fit buys the second, at the cost of a worse fit to both the \Ha LF and the decrements. We therefore keep $p_{\Ha}$ free and report the constrained fit as a variant.

We also find in our baseline analysis that $\sigma_A$ is consistent with zero: $25\%$ of the posterior lies below $0.05$~mag, and we quote it as an upper limit,
$\sigma_A < 0.35$~mag ($95\%$). This pile-up at the boundary is not an artefact of the prior: a dispersion cannot be negative, so the boundary is physical, and the pile-up implies that the
attenuation of the galaxies in our \Ha LF and Balmer decrement datasets is consistent with no intrinsic scatter about Eq.~\eqref{eq:aha} beyond what the measurement errors already allow. This result, however, is partly limited by our Balmer decrement sample. First, the dispersion of the censored Gaussian in Eq.~\eqref{eq:sdtrunc} tends to zero below the
switch-on, and the majority of the galaxies of Ref.~\cite{Sandles2024} sit there, so the information comes mostly from the data of Ref.~\cite{Tsujita2025}. Second, the scatter is covered by the large errors we assume: the decrement is fitted at $\chi^2/n = 0.80$, leaving nothing for an intrinsic term to explain. Future data will help us refine this statement.

Two parameters of the dust and decrement laws are only weakly constrained (Table~\ref{tab:posterior}): the redshift trend of the attenuation, $r=-0.17^{+0.14}_{-0.16}$, lies one standard deviation below zero, and the evolution of the intrinsic decrement, $\beta_1=0.013^{+0.089}_{-0.091}$, is prior-dominated. We keep both free in the baseline rather than fixing them at zero, so that their uncertainty propagates into the H$\alpha$-sector posteriors and into the forecasts.

The tests in the rest of this appendix check the assumptions behind these results. Since the UV and \Ha\ sectors are separable (\S\ref{sec:results_joint_sep}), in these tests we sample only the \Ha\ parameters, holding the star-formation backbone at the medians of the UV-only posterior. The exception is the last test (Appendix~\ref{app:halpha_lensed}), which repeats the
joint fit without the lensed \Ha LF.

\vspace*{-.4cm}
\subsection{The attenuation curve}
\label{sec:results_natt}
\vspace*{-.2cm}

In our baseline, we fix the attenuation index at the value implied by Ref.~\cite{Cardelli:1989fp}, $n_{\rm att}=1.177$. Here, we instead run the fit with $n_{\rm att}$ free, sampling it with a Gaussian prior $\mathcal{N}(1.177,0.25)$ to span the measured curves~\cite{Cardelli:1989fp,Calzetti2000,Reddy2020}. We obtain $n_{\rm att}=0.92^{+0.23}_{-0.20}$ (Fig.~\ref{fig:Ha_ellipses}) with a lower tail at the edge of the range, while the H$\alpha$-sector $\chi^2$ does not improve for the extra parameter.
The data pull the index towards greyer curves, i.e.,~dust attenuates different wavelengths more similarly. Even against the prior, the posterior reaches the lower edge of its
range, $n_{\rm att}=0.6$, greyer than any curve that has been measured. Moreover, freeing the index loosens the dust sector: the errors on $q$ and $p_{\Ha}$ and the upper limit on $\sigma_A$ all grow, and so do the correlations within the line sector. Nevertheless, $p_{\Ha}>1$ holds, since above the data
constrain $p_{\Ha}-0.4q$, which barely moves.

Changing the attenuation index rescales the amplitude of the dust law: since the decrement constrains $0.4\,(r_{\rm H\beta}-1)\,A_{\Ha}$, with $r_{\rm H\beta}=(\lambda_{\Hb}/\lambda_{\Ha})^{-n_{\rm att}}$ (Eq.~\eqref{eq:dec}), the whole of $A_{\Ha}$ scales as $1/(r_{\rm H\beta}-1)$. For the free-index value, this scaling predicts the dust parameters to rise by a factor $1.33$ with respect to the baseline, to $A_1=0.169$, $q=0.96$ and $\sigma_A=0.144$. For the Calzetti index, $n_{\rm att}=1.079$~\cite{Calzetti2000}, the same
scaling gives a factor $1.108$ on $A_1$, $q$ and $\sigma_A$ with respect to the baseline, which moves them by about $0.3\sigma$ at most. The choice of attenuation curve is thus a $10\%$ systematic on the dust amplitude.

\vspace*{-.4cm}
\subsection{H$\alpha$ attenuation tied to the UV}
\label{sec:aha_tie}
\vspace*{-.2cm}

In our baseline the H$\alpha$ attenuation is fitted, independently of the UV correction (\S\ref{sec:model_dust}). As a test, we replace Eq.~\eqref{eq:aha} with the attenuation the UV correction implies,
\begin{equation}
    A_{\Ha}=\frac{k(\Ha)}{k(1600\,{\rm \AA})}\,\frac{A_{\rm UV}(z,M_{\rm UV}^{\rm obs})}{E_{\rm s}/E_{\rm g}},
\end{equation}
where $M_{\rm UV}^{\rm obs}$ is the observed magnitude of a galaxy of the given SFR and $k(1600\,{\rm \AA})=9.97$ is that of the Calzetti curve. We use the two conventions found in the literature, without mixing them: that of Ref.~\cite{Calzetti2000}, $E_{\rm s}=0.44\,E_{\rm g}$ with the Galactic curve for the line, $k(\Ha)=2.53$~\cite{Cardelli:1989fp}, and equal stellar and nebular reddening with the Calzetti curve for both, $k(\Ha)=3.33$, as in Refs.~\cite{Bouwens2016,Llerena2025}. The tied law has no free parameter: we remove $A_1$, $q$ and $r$ from the fit, and in this case $\sigma_A$ describes the scatter around the fixed relation. At $z=5$ and $\lsfr=1$, the two laws give $A_{\Ha}=0.50$ and $0.29$~mag, growing by $0.32$ and $0.19$~mag per dex, against $A_1<0.30$~mag and $q=0.73$~mag per dex in our fit.

Both tied laws describe the data worse. With respect to the baseline \Ha\ fit, $-2\ln\mathcal{L}$ grows by $22.0$ for the convention of Ref.~\cite{Calzetti2000} and by $10.5$ for equal reddening, for three fewer parameters; the \Ha LF and the Balmer decrement both contribute.
The data prefer less dust at moderate SFR, and a steeper growth with SFR, than the UV correction implies, consistently with the lower limit on $q$ found in \S\ref{sec:fit_results}.

The tied laws move the parameters of the \Ha\ luminosity in a definite direction. The extra dust at moderate SFR is compensated by a higher normalisation, $\Delta\kappa=+0.03^{+0.07}_{-0.12}$ and $-0.08^{+0.08}_{-0.14}$ against $-0.13^{+0.10}_{-0.15}$ in the baseline \Ha\ fit, and the shallower dust slope by a lower $p_{\Ha}$, $1.13\pm0.05$ and $1.07\pm0.05$ against $1.19\pm0.08$. The superlinearity survives with the convention of Ref.~\cite{Calzetti2000} ($95\%$ lower limit $1.055$), but not with equal reddening: the slope of the H$\alpha$\,-\,SFR relation is partly degenerate with that of the dust law, which in our fit the Balmer decrement constrains. With the convention of Ref.~\cite{Calzetti2000}, the scatter around the tied law grows to $\sigma_A=0.24^{+0.13}_{-0.11}$~mag, while with equal reddening $\sigma_A<0.37$ ($95\%$). We do not adopt either law, since the data disfavour both, but they set the size of the dust systematic on the \Ha\ calibration: a dust law tied to UV raises its normalisation and weaken its SFR dependence.

\vspace*{-.4cm}
\subsection{The Balmer decrement data}
\vspace*{-.2cm}

The baseline includes the decrement data of Refs.~\cite{Tsujita2025} and~\cite{Sandles2024}: every galaxy of the former lies above the dust switch-on, where the latter have almost no leverage (\S\ref{sec:data_dec}). Hence, Ref.~\cite{Tsujita2025} carries most of the information on the dust slope $q$ and, through it, on $p_{\Ha}$.

Note that Ref.~\cite{Tsujita2025} gives two SFRs for each galaxy, from parametric and non-parametric star-formation histories (\S\ref{sec:data_dec}). Replacing the parametric SFRs with the non-parametric ones moves no parameter by more than $0.2\sigma$, so we keep the parametric values.

\vspace*{-.4cm}
\subsection{Luminosity cut of the \Ha LF}
\label{sec:halpha_lcut}
\vspace*{-.2cm}

In our baseline, we exclude the \Ha LF points brighter than $\log_{10}(L_{\Ha}/{\rm erg\,s^{-1}})=43.0$, where AGN contamination grows (\S\ref{sec:data_half}). To test this choice, we lower the cut to $42.5$, which removes $7$ of the $21$ \Ha LF points. With respect to the baseline \Ha\ fit, the medians barely move, by at most $0.36\sigma$ on $p_{\Ha}$, while the uncertainties on $\Delta\kappa$, $p_{\Ha}$, $f_{\Ha}$ and $r$ grow by $40$\,-\,$50\%$; those of the dust parameters, set by the decrements, do not change. The superlinear slope does not depend on the brightest bins: the $95\%$ lower limit on $p_{\Ha}$ is $1.064$, against $1.057$ with the baseline cut. The lower bound on $f_{\Ha}$, instead, does: without these bins its $5$th percentile falls from $0.70$ to $0.25$, and the agreement of the average \Ha\ luminosity with Ref.~\cite{Kennicutt1998} at the pivot (\S\ref{sec:Hadeficit}) still holds, but with an uncertainty about $2.5$ times larger.

Five of the seven removed points lie above the prediction of this fit, by up to a factor of $4$, but each by less than $2\sigma$: together they are predicted with $\chi^2=11.9$ for $7$ points. AGN are unlikely to produce this excess: the broad-line H$\alpha$ emitters are removed from the \Ha LF of Ref.~\cite{CoveloPaz2025}, none is found in the sample of Ref.~\cite{Fu2025}, and narrow-line AGN are estimated to contribute $\lesssim10\%$ of the observed H$\alpha$ luminosity density~\cite{Fu2025}. The bright end of the \Ha LF most likely traces the width of the H$\alpha$ luminosity distribution of star-forming galaxies, which our model describes through $f_{\Ha}$.

\vspace*{-.4cm}
\subsection{The lensed \Ha LF}\label{app:halpha_lensed}
\vspace*{-.2cm}

Our baseline includes the lensed \Ha LF of Ref.~\cite{Fu2025}, which reaches
luminosities roughly an order of magnitude fainter than the blank-field one of
Ref.~\cite{CoveloPaz2025} (\S\ref{sec:data_half}). To test how much our results rely on
it, we repeat the joint fit without it, sampling all 15 parameters. The fit gives
$\chi^2=120.6$ on its 161 points, and predicts the seven excluded points with
$\chi^2=6.9$: the lensed sample is consistent with the fit to the other data.

No parameter moves by more than $0.8\sigma$. The normalisation and the scatter of the \Ha\ luminosity are
unaffected: $\Delta\kappa=-0.08^{+0.10}_{-0.15}$~dex and $f_{\Ha}=1.11^{+0.47}_{-0.38}$,
against $-0.11^{+0.11}_{-0.15}$~dex and $1.18^{+0.48}_{-0.40}$ in the baseline. The slope,
instead, decreases to $p_{\Ha}=1.130^{+0.105}_{-0.095}$, and its uncertainty grows by
about $20\%$: the median remains above unity, but the $95\%$ lower limit falls from $1.061$ to
$0.976$. The slope of the attenuation decreases with it,
$q=0.604^{+0.273}_{-0.239}$~mag\,dex$^{-1}$ against $0.724^{+0.269}_{-0.250}$, and still
requires the attenuation to grow with SFR.

The two slopes move together because their combination $p_{\rm eff}=p_{\Ha}-0.4q$, which
sets the observed luminosity above the dust switch-on, does not change:
$p_{\rm eff}=0.89^{+0.08}_{-0.09}$, against $0.91^{+0.09}_{-0.10}$ in the baseline,
while the correlation between $p_{\Ha}$ and $q$ grows from $0.51$ to $0.60$. The
blank-field \Ha LF starts at $\log_{10}(L^{\rm obs}_{\Ha}/{\rm erg\,s^{-1}})\simeq41.9$,
within the range in which the attenuation switches on ($41.6$\,-\,$42.1$,
\S\ref{sec:forecast_spherex}): it constrains mostly $p_{\rm eff}$, and separates
$p_{\Ha}$ from $q$ only through the Balmer decrements. The lensed sample reaches below
the switch-on, where the observed slope is $p_{\Ha}$ itself. The preference for a superlinear relation therefore relies in part on the faint end of
the \Ha LF, which at present only the lensed sample measures, but not only on it: the
blank-field \Ha LF and the Balmer decrements alone still prefer $p_{\Ha}>1$, with $92\%$
of the posterior above unity.

\vspace*{-.4cm}
\section{Roman number counts and covariance}
\label{app:roman}
\vspace*{-.2cm}

The Roman forecast of \S\ref{sec:forecast_roman} needs to estimate the number of galaxies Roman detects in each redshift shell and magnitude bin, and the covariance of these counts. Here we describe how we compute them and, in \S\ref{app:forecast_roman_fisher}, the Fisher matrix that follows.

We estimate the number of galaxies Roman observes in a redshift shell $z_1<z<z_2$ and in a magnitude bin of width $\Delta M_{\rm UV}=0.5$ centred on $M_{{\rm UV},i}$ as
\begin{equation}
\begin{aligned}
  N_i &= \Phi_{\rm UV}(M_{{\rm UV},i}, z)\,\Delta M_{\rm UV}\,\Delta V,
  \\   \Delta V &= \Omega_{\rm sky}\int_{\chi(z_1)}^{\chi(z_2)}\chi^2\,{\rm d}\chi=\frac{\Omega_{\rm sky}}{3}\left[\chi^3(z_2)-\chi^3(z_1)\right],
  \label{eq:roman_counts}
\end{aligned}
\end{equation}
with $\Phi_{\rm UV}$ the model UVLF, Eq.~\eqref{eq:uvlf}, averaged over the shell, $\Omega_{\rm sky}$ the solid angle of the survey in steradians, and $\chi$ the comoving distance.

We treat different redshift shells as independent, while within each shell we account for the correlations between the counts in different magnitude bins. Following Ref.~\cite{Robertson:2010sh}, we write the covariance between bins $i$ and $j$ as the sum of Poisson noise and sample variance, to which we add a systematic floor,
\begin{equation}
  \mathsf{C}_{ij} = \underbrace{\delta_{ij}N_i}_{\rm Poisson}
  + \underbrace{\sigma_V^2\,b_i b_j N_i N_j}_{\rm sample\ variance}
  + \underbrace{\delta_{ij}\,\mathcal{S}^2 N_i^2}_{\rm systematic\ floor}.
  \label{eq:roman_cov}
\end{equation}
The first is the shot noise of counting $N_i$ Poisson-distributed galaxies. The second arises because all bins sample the same large-scale structure: a density contrast $\delta_V$, averaged over the shell, changes the counts in bin $i$ by $b_i\delta_V N_i$, where $b_i$ is the bias of the galaxies in that bin, so that all bins fluctuate together; $\sigma_V^2$ is the variance of $\delta_V$. The third is a fractional error floor, which we set to $\mathcal{S}=0.02$ to account for photometric-redshift contamination, completeness and magnification bias, none of which would otherwise be neglected in the Fisher analysis.

We compute $b_i$ as the Sheth\,-\,Tormen halo bias~\cite{Sheth:1999mn}, weighted by the galaxies each halo contributes to the bin,
\begin{equation}
  b_i=\frac{\int{\rm d}M_h\,\frac{{\rm d}n}{{\rm d}M_h}\,\langle N_i|M_h,z\rangle\,b_{h}(M_h)}{\int{\rm d}M_h\,\frac{{\rm d}n}{{\rm d}M_h}\,\langle N_i|M_h,z\rangle},
  \label{eq:roman_bias}
\end{equation}
where $\langle N_i|M_h,z\rangle$, the expected number of galaxies in bin $i$ hosted by a halo of mass $M_h$, is obtained by integrating over the bin the same Gaussian in $M_{\rm UV}$ that defines the UVLF in Eq.~\eqref{eq:uvlf}. At $z\simeq10$\,-\,$11$ our faint-end biases, $b=8.1$\,-\,$8.9$, match those measured for JWST Lyman-break galaxies, $b=8.1$\,-\,$9.6$~\cite{Dalmasso:2024dhc,Dalmasso2026}. At $z\simeq5.5$\,-\,$7$, instead, our biases are lower than the measured values, $b=5.6$ at $z=5.5$~\cite{Dalmasso2026} and $8.6^{+0.9}_{-1.0}$ at $z=7.2$~\cite{Barone-Nugent:2014eqa}, even though those samples are fainter than ours and should be less biased. These measurements, however, come from small fields, highly sensitive to cosmic variance, so the mismatch is not conclusive.

To compute $\sigma_V$, the rms of the linear density contrast, we approximate each shell by a rectangular box defined by its depth and the survey solid angle~\cite{Moster2011}:
\begin{equation}
\begin{aligned}
  \sigma_V^2 &= \frac{1}{V^2}\int_V\!\!\int_V
  \xi(|\mathbf{r}_1-\mathbf{r}_2|)\,{\rm d}^3r_1\,{\rm d}^3r_2\\
&  = \frac{1}{V}\int{\rm d}^3r\ \xi(r)\prod_{i=1}^{3}\left(1-\frac{|r_i|}{L_i}\right),
\end{aligned}
  \label{eq:sigmaV}
\end{equation}
with the second integral over $|r_i|<L_i$, $L_{1,2}=\chi(\bar z)\sqrt{\Omega_{\rm sky}}$ and $L_3=\chi(z_2)-\chi(z_1)$ the sides of the box, $\bar z$ the centre of the shell, and $\xi(r) = (2\pi^2)^{-1}\int k^2 P_{\rm lin}(k,\bar z)\,j_0(kr)\,{\rm d}k$ the linear matter correlation function~\cite{Trenti:2007dh}.

The diagonal of $\mathsf{C}$ gives the expected error on each count, $\sigma_{N,i}=\sqrt{\mathsf{C}_{ii}}$, and hence the UVLF fractional error,
\begin{equation}
  \frac{\sigma_{\Phi,i}}{\Phi_i}=\frac{\sqrt{\mathsf{C}_{ii}}}{N_i}=\left(\frac{1}{N_i}+b_i^2\sigma_V^2+\mathcal{S}^2\right)^{1/2}.
  \label{eq:roman_frac}
\end{equation}

To test how reliable these errors are, we apply Eq.~\eqref{eq:roman_cov}, without the floor, to the JWST survey of Ref.~\cite{Donnan2024}, which we treat as a single box of $370$~arcmin$^2$ with $\Delta z$ set by the observed redshift bin; these errors are the dashed lines in Fig.~\ref{fig:roman_uvlf_errors}. The errors published in Ref.~\cite{Donnan2024} combine Poisson noise with a cosmic variance estimated at $15$\,-\,$25\%$, close to the $b\sigma_V=0.12$\,-\,$0.21$ we obtain. In the Poisson-limited bright bins, our errors are $0.8\times$\,-\,$1.0\times$ the published ones; in the faint bins, instead, they are $1.8\times$\,-\,$2.8\times$ smaller. This is expected: Ref.~\cite{Donnan2024} uses each sub-field only where it is at least $50\%$ complete, so the faintest bins are measured only in the deepest fields of the survey, and with completeness corrections. Our estimate includes neither effect, and neither does our Roman forecast, which may therefore be optimistic by a similar factor.

\vspace*{-.4cm}
\subsection{Fisher forecast}
\label{app:forecast_roman_fisher}
\vspace*{-.2cm}

In each redshift shell, the Fisher matrix is $F_{ab}=\sum_{ij}\partial_a N_i\,(\mathsf{C}^{-1})_{ij}\,\partial_b N_j$, with $\partial_a$ the derivative with respect to parameter $a$. Within the shell, $\mathsf{C}$ is the sum of a diagonal matrix, $D_i = N_i + \mathcal{S}^2N_i^2$, and the sample-variance term $\sigma_V^2\,u_iu_j$, with $u_i=b_iN_i$. Its inverse follows analytically from the Sherman\,-\,Morrison identity~\cite{Sherman1950}, 
\begin{equation}
  F_{ab} = \sum_i \frac{\partial_a N_i\,\partial_b N_i}{D_i}
  - \frac{\sigma_V^2\left(\sum_i \frac{b_i N_i\,\partial_a N_i}{D_i}\right)
          \left(\sum_j \frac{b_j N_j\,\partial_b N_j}{D_j}\right)}
         {1+\sigma_V^2\sum_i b_i^2\frac{N_i^2}{D_i}}.
  \label{eq:roman_fisher}
\end{equation}
The first term is the information of independent bins; the second removes what the bins share through the common density fluctuation. We checked that Eq.~\eqref{eq:roman_fisher} reproduces the brute-force inversion of $\mathsf{C}$ to a relative precision of $10^{-14}$. We then sum the Fisher matrices of the independent redshift shells and, to combine Roman with JWST, add the inverse of the covariance of our joint posterior; inverting the total gives the forecast errors on the parameters. Since the UV counts do not depend on the H$\alpha$ parameters, their derivatives vanish identically, and Roman informs the H$\alpha$ sector only through its correlations with the SFR parameters in the JWST posterior.

\vspace*{-.4cm}
\section{SPHEREx power spectrum and noise}\label{app:spherex}
\vspace*{-.2cm}

The SPHEREx forecast of \S\ref{sec:forecast_spherex} needs the observed H$\alpha$ power spectrum, the instrumental noise and the number of modes SPHEREx measures. Here we describe how we compute them and, in \S\ref{app:forecast_spherex_fisher}, the signal-to-noise ratio and the Fisher matrix that follow.

The observed power spectrum is the sum of the clustering and shot-noise terms, both proportional to $\langle I_{\Ha}\rangle^2$ and smoothed by the voxel window (see, e.g.,~\cite{Bernal:2019jdo}):
\begin{equation}
  P_{\rm obs}(k_\perp,k_\parallel) = \left[P_{\rm clust}(k) + P_{\rm shot}\right]
                                      W^2(k_\perp,k_\parallel).
  \label{eq:spherex_pobs}
\end{equation}
Here, $k = (k_\perp^2+k_\parallel^2)^{1/2}$, with $k_\perp$ and $k_\parallel$ the wavenumbers transverse and parallel to the line of sight (LoS), and the anisotropic window is the product of the top-hat transforms of the pixel and of the spectral channel with a Gaussian point-spread function (PSF), 
\begin{equation}
  W(k_\perp,k_\parallel)=j_0^2\!\left(\frac{k_\perp L_\perp}{2}\right)j_0\!\left(\frac{k_\parallel L_{\rm chan}}{2}\right)e^{-k_\perp^2s^2/2},
  \label{eq:spherex_window}
\end{equation}
with $j_0(x)=\sin x/x$, $L_\perp\simeq0.25$~Mpc the comoving size of a pixel, $L_{\rm chan}=22$\,-\,$98$~Mpc the comoving depth of a spectral channel, which depends on the band, and $s$ the comoving Gaussian width of the PSF. We take the PSF width from Ref.~\cite{Bock:2025ijl}, using the largest value it quotes for the focal plane where H$\alpha$ falls and scaling it with wavelength as for a diffraction-limited PSF.
For SPHEREx, an anisotropic treatment is crucial: the transverse and LoS resolutions differ by two orders of magnitude,
$  k_\perp^{\rm max} = \pi/L_\perp \simeq 12\text{\,-\,}14\ {\rm Mpc^{-1}}$, $k_\parallel^{\rm max} = \pi/L_{\rm chan} \simeq 0.03\text{\,-\,}0.14\ {\rm Mpc^{-1}}$,
and an isotropic treatment, which would cut every mode at $k=k_\parallel^{\rm max}$, would discard all modes with large $k_\perp$ and small $k_\parallel$, which instead are well resolved.

We compute the clustering power spectrum with \textsc{oLIMpus}~\cite{Libanore:2025wtu},\footnote{\textsc{oLIMpus} does not use Eq.~\eqref{eq:spherex_pclust} directly. Following \textsc{Zeus21}~\cite{Munoz:2023kkg}, it models the luminosity density as a second-order log-normal function of the linear density field smoothed over $R$, $\rho_L\propto\exp(\gamma_R\delta_R+\gamma_R^{\rm NL}\delta_R^2)$, and computes its two-point function analytically. To linear order in $\delta_R$, this gives $P_{\rm clust}\simeq\langle I_{\Ha}\rangle^2\,[\gamma_R/(1-2\gamma_R^{\rm NL}\sigma_R^2)]^2\,W^2(k,R)\,P_m(k,z)$, with $\sigma_R^2$ the variance of $\delta_R$. The effective coefficient in square brackets plays the role of $\bar b_{\Ha}$, while the window $W(k,R)$ suppresses the power spectrum at $k\gtrsim1/R$; we use $R=0.5$~Mpc. \textsc{oLIMpus} is publicly available at \url{https://github.com/slibanore/oLIMpus}.}
whose prediction on large scales reduces to the form commonly used in the literature~\cite{Bernal:2019jdo},
\begin{equation}
\begin{aligned}
  P_{\rm clust}(k,z) &= \langle I_{\Ha}\rangle^2(z)\,\bar b_{\Ha}^2(z)\,P_m(k,z),\\
  \bar b_{\Ha}(z) &= \frac{\int{\rm d}M_h\,\frac{{\rm d}n}{{\rm d}M_h}\,\langle L_{\Ha}^{\rm obs}(M_h,z)\rangle\,b_h(M_h,z)}{\int{\rm d}M_h\,\frac{{\rm d}n}{{\rm d}M_h}\,\langle L_{\Ha}^{\rm obs}(M_h,z)\rangle},
\end{aligned}
  \label{eq:spherex_pclust}
\end{equation}
where $P_m$ is the linear matter power spectrum and $b_h$ the Sheth\,-\,Tormen halo bias~\cite{Sheth:1999mn}, so that $\bar b_{\Ha}$ is the luminosity-weighted bias of the H$\alpha$ emission. 
We neglect the Kaiser term describing the redshift-space distortions: this term grows with $(k_\parallel/k)^2$ and is negligible here, since the modes that carry the information have $k_\perp>1$~Mpc$^{-1}$ and $k_\parallel\le0.14$~Mpc$^{-1}$.

The shot noise depends instead on the first and second moments of the observed luminosity at fixed halo mass:
\begin{equation}
\begin{aligned}
 P_{\rm shot}(z) &= \left[\frac{c}{4\pi\,\nu_{\Ha}H(z)}\right]^2\int{\rm d}M_h\,\frac{{\rm d}n}{{\rm d}M_h}\,\langle (L_{\Ha}^{\rm obs})^2(M_h,z)\rangle\\
 &= \langle I_{\Ha}\rangle^2(z)\,\frac{\int {\rm d}M_h\,\frac{{\rm d}n}{{\rm d}M_h}\,
                         \langle (L_{\Ha}^{\rm obs})^2(M_h,z)\rangle}
                        {\left[\int {\rm d}M_h\,\frac{{\rm d}n}{{\rm d}M_h}\,
                         \langle L_{\Ha}^{\rm obs}(M_h,z)\rangle\right]^2}.
 \label{eq:spherex_shot}
\end{aligned}
\end{equation}
The shot noise is the term most sensitive to the luminosity scatter: for a log-normal of width $\sigma_{\Ha}$, $\langle (L_{\Ha}^{\rm obs})^2\rangle=\langle L_{\Ha}^{\rm obs}\rangle^2\exp[(\ln 10\,\sigma_{\Ha})^2]$, so that, at fixed mean intensity, the shot noise grows exponentially with $\sigma_{\Ha}^2$.
In the model constrained in this paper, $\sigma_{\Ha}$ depends on the SFR through $p_{\rm eff}$ and the dust switch; to account for this, we extend \textsc{oLIMpus}, which takes a single scatter for each line, to evaluate it halo by halo, at each halo's SFR.

The instrument adds a white noise which, unlike the signal, is not smoothed by the window:
\begin{equation}
  P_N = \sigma_I^2\,V_{\rm vox},
  \label{eq:spherex_noise}
\end{equation}
with $\sigma_I$ the $1\sigma$ noise on the intensity in a voxel and $V_{\rm vox}=L_\perp^2L_{\rm chan}$ the comoving volume of a voxel. We take $\sigma_I$ from the published $1\sigma$ per-pixel surface-brightness
sensitivity in each spectral channel~\cite{Bock:2025ijl}, for the two survey modes: the all-sky survey over
$23\,800$~deg$^2$ and the deep survey, two fields of $\sim100$~deg$^2$. 

Finally, the number of modes the survey measures also depends on the two resolutions:
\begin{equation}
 N_{\rm modes} = \frac{V_{\rm surv}}{L_\parallel}\,\frac{k_\perp\,{\rm d}k_\perp}{2\pi}\,w_n,
  \label{eq:spherex_nmodes}
 \end{equation}
with  $k_\parallel = {2\pi n}/{L_\parallel}$, $n = 0,\dots,{L_\parallel}/{2L_{\rm chan}}$. Here, $L_\parallel$ is the comoving depth of the bin, $V_{\rm surv}$ its comoving volume over the survey area, and $w_0=1/2$, $w_{n>0}=1$.
Combining these ingredients, we estimate the uncertainty on the power spectrum in each cell of the $(k_\perp,k_\parallel)$ grid, i.e.,~each $k_\perp$ bin of width ${\rm d}k_\perp$ at one of the discrete $k_\parallel$ of Eq.~\eqref{eq:spherex_nmodes}. If the $N_{\rm modes}$ modes of a cell are independent and Gaussian, the power measured in it has an error
\begin{equation}
  \sigma_P=\frac{P_{\rm obs}+P_N}{\sqrt{N_{\rm modes}}},
  \label{eq:spherex_sigmaP}
\end{equation}
where the first term is the sample variance of the signal and the second the instrumental noise. 
We then average the cells in logarithmic shells of $|k|$ of width $\Delta\log_{10}k=0.5$ (starting at $2\times10^{-4}$~Mpc$^{-1}$), after dividing each cell by the window,\footnote{In the highest shells the window changes by a large factor from one cell to the next, so the cells measure different values of $P_{\rm obs}$. Dividing each cell by its window makes all of them measure the same quantity, $P_{\rm clust}+P_{\rm shot}$, which can then be averaged without losing information. This division scales the signal and the error of a cell by the same factor, so it leaves their ratio unchanged.} with inverse-variance weights:
\begin{equation}
  \hat P=\sigma_{\hat P}^{2}\sum_{\rm cells}\frac{W^2P_{\rm obs}}{\sigma_P^2},\qquad
  \sigma_{\hat P}^{-2}=\sum_{\rm cells}\frac{W^4}{\sigma_P^2}.
  \label{eq:spherex_shell}
\end{equation}
Figure~\ref{fig:spherex_kernel} shows the observed power spectrum, which includes the window: there, we multiply each $\hat P$ and its error $\sigma_{\hat P}$ by the average of $W^2$ over the cells of the shell. Since the value and the error are multiplied by the same factor, each point keeps the SNR that enters Eq.~\eqref{eq:spherex_snr}.

\vspace*{-.4cm}
\subsection{Forecast}
\label{app:forecast_spherex_fisher}
\vspace*{-.2cm}

First of all, we estimate the signal-to-noise ratio (SNR) of the H$\alpha$ auto-power spectrum,
\begin{equation}
    {\rm SNR}^2 = \sum_{\rm shells}\left(\frac{\hat P}{\sigma_{\hat P}}\right)^2,
    \label{eq:spherex_snr}
\end{equation}
summed over the shells of each bin, with $\hat P$ and $\sigma_{\hat P}$ from Eq.~\eqref{eq:spherex_shell}.
Second, we compute the Fisher matrix of the parameters of our model,
\begin{equation}
  F_{ab}=\sum_{\rm bins}\sum_{\rm shells}\frac{\partial_a\hat P\,\partial_b\hat P}{\sigma_{\hat P}^2},
  \label{eq:spherex_fisher}
\end{equation}
with the weights of Eq.~\eqref{eq:spherex_shell} held at the fiducial model, and we combine it with the JWST posterior. Averaging in shells raises the resulting errors by at most $2\%$ with respect to summing over the individual cells.

Our results for the deep survey SNR are collected in Table~\ref{tab:spherex_snr}, while the Fisher results are in the main text. Table~\ref{tab:spherex_snr} also separates the contribution of the clustering term. We can compare these results with previous forecasts in the literature. Ref.~\cite{Gong2017} forecasts a clustering $\mathrm{SNR}=7.1$ for H$\alpha$ at $z\simeq4$ over
the SPHEREx deep survey, against our $6.3$ at $4.0<z<4.5$. At $z\simeq4.8$, the two differ more: Ref.~\cite{Gong2017} forecasts ${\rm SNR}=1.3$, while we find $\sim 3.1$. This growth of the ratio with redshift is consistent with that of our mean intensity relative to theirs.

\begin{table}[t]
\centering
\caption{SNR of the \Ha\ auto-spectrum for the SPHEREx deep survey. Ref.~\cite{Gong2017} reports the SNR of the clustering term alone, so our right column is the one to compare with.}
\label{tab:spherex_snr}
\begin{tabular}{|c|cc|}
\hline
$z$ & total SNR & clustering SNR \\\hline$4.00$\,-\,$4.50$ & $31.2$ & $6.3$ \\
$4.50$\,-\,$4.82$ & $13.7$ & $3.3$ \\
$4.82$\,-\,$5.30$ & $14.8$ & $2.9$ \\
$5.30$\,-\,$5.73$ & $6.5$ & $1.2$ \\
$5.73$\,-\,$6.20$ & $2.9$ & $0.4$ \\
$6.20$\,-\,$6.61$ & $1.1$ & $0.1$ \\
\hline
\end{tabular}
\end{table}

The total SNR is much larger than the clustering-only one, although the instrumental noise exceeds the shot noise in every bin: $P_N/P_{\rm shot}=113$ at $4.0<z<4.5$, rising to $4200$ at $6.20<z<6.61$. In this regime the SNR grows as $\sqrt{N_{\rm modes}}\,P_{\rm obs}/P_N$, and SPHEREx measures a very large number of transverse modes up to $k_\perp^{\rm max}$: the total SNR comes from the shot noise at large $k_\perp$, summed over many individually undetectable modes, whereas the clustering term is confined to low $k$, where the modes are few. The only exception to the decreasing trend with redshift is the rise from $13.7$ to $14.8$ across $z=4.82$, caused by the $R=35\to110$ transition rather than by astrophysics: the finer channels of the $R=110$ band raise $k_\parallel^{\rm max}$ from $0.033$ to $0.108$~Mpc$^{-1}$, and with it the number of radial modes. Our results agree qualitatively with Ref.~\cite{Ambrose:2026ien}, which simulates SPHEREx intensity maps of several lines, and finds that instrumental noise dominates the maps on most scales, and that the detectable signal lies in the shot-noise regime.

\bibliographystyle{apsrev4-2}
\bibliography{refs}

\end{document}